\documentclass[11pt]{article}

 \usepackage{amsmath,   amssymb,amsfonts,xspace,graphicx,relsize,bm,mathtools,xcolor}
    \usepackage{mathrsfs}
    \usepackage[pagebackref]{hyperref}
    \usepackage{enumerate,enumitem}
    \usepackage{bm}
 \hypersetup{
	colorlinks,
	linkcolor={blue!100!black},
	citecolor={red!100!black},
}
\usepackage{booktabs}
\usepackage{amsmath}
\usepackage[margin=1in]{geometry}
\usepackage{amsmath,amssymb,amsthm}
\usepackage{graphicx}
\usepackage{comment}

\usepackage[capitalise]{cleveref}
\def\01{\F}
\usepackage{tcolorbox}
\newtheorem{theorem}{Theorem}[section]

\newtheorem{definition}[theorem]{Definition}

\newtheorem{corollary}[theorem]{Corollary}

\providecommand{\Sym}{\operatorname{Sym}}

\providecommand{\Aut}{\operatorname{Aut}}
\providecommand{\Iso}{\operatorname{Iso}}
\providecommand{\GL}{\operatorname{GL}}
\providecommand{\poly}{\operatorname{poly}}
\providecommand{\polylog}{\operatorname{polylog}}
\providecommand{\F}{\mathbb{F}}

\providecommand{\ket}[1]{\lvert #1\rangle}

\newtheorem{lemma}[theorem]{Lemma}

\newcommand{\FF}{\mathbb{F}}
\usepackage[linesnumbered,ruled,vlined]{algorithm2e}
\usepackage{circledsteps}

\makeatletter
\def\widebreve{\mathpalette\wide@breve}
\def\wide@breve#1#2{\sbox\z@{$#1#2$}%
     \mathop{\vbox{\m@th\ialign{##\crcr
\kern0.08em\brevefill#1{0.8\wd\z@}\crcr\noalign{\nointerlineskip}%
                    $\hss#1#2\hss$\crcr}}}\nolimits}
\def\brevefill#1#2{$\m@th\sbox\tw@{$#1($}%
  \hss\resizebox{#2}{\wd\tw@}{\rotatebox[origin=c]{90}{\upshape(}}\hss$}

\usepackage{url}
\def\01{\F}

\newcommand{\floor}[1]{\lfloor{#1}\rfloor}

\newcommand{\compcap}{\mathrm{cap} \,}

\providecommand{\id}{\textsf{id}}
\newcommand{\calG}{\mathcal G}

\newcommand{\A}{\ensuremath{\mathcal{A}}}

\usepackage{enumitem}

\usepackage{braket}

\newcommand{\GI}{\mathsf{GI}}
\newcommand{\FPT}{\mathsf{FPT}}

\usepackage{setspace}
\SetKwInput{KwInput}{Input}
\SetKwInput{KwOutput}{Output}
\SetKw{Reject}{reject}
\SetKw{Accept}{accept}
\usepackage{thm-restate,mathrsfs} 

\newcommand{\SWAP}{\operatorname{SWAP}}

\providecommand{\Sym}{\mathrm{Sym}}

\providecommand{\Aut}{\mathrm{Aut}}
\providecommand{\Iso}{\mathrm{Iso}}
\providecommand{\Comp}{\mathrm{Comp}}

\usepackage{graphicx}

\newcommand{\ListIso}{\mathsf{ListIso}}

\usepackage{subcaption}
\usepackage{tocloft}

\usepackage{quantikz}

\newcommand{\NewRes}{\mathsf{NewRestriction}}

\begin{document}
\date{}
\title{Graph Isomorphism in Parameterized Quantum Polynomial Time}
\author{
Srinivasan Arunachalam\\[2mm]
IBM Research\\
\small Silicon Valley Lab\\
\small \texttt{Srinivasan.Arunachalam@ibm.com}
\and
Arkopal Dutt\\[2mm]
IBM Research\\
\small Cambridge Lab\\\small \texttt{arkopal@ibm.com}\and
Louis Schatzki\\[2mm]
IBM Research\\
\small Cambridge Lab\\
\small \texttt{l.schatzki@ibm.com}
}
\maketitle
\begin{abstract}
A longstanding question is whether graph isomorphism for $n$-vertex graphs of maximum degree \(d\) admits a fixed-parameter tractable ($\FPT$) algorithm. The best known classical algorithms run in time \(n^{O(\log d)}\). In this work, we resolve the quantum analogue of this question by giving a quantum  $\FPT$ algorithm running in time $\poly(n,d^{\log d})$.  In particular, our algorithm solves graph isomorphism in quantum polynomial time for graphs of degree $2^{O(\sqrt{\log n})}$.\footnote{
While finalizing this manuscript, we learned of
the concurrent work of~\cite{github26}, which
establishes the same asymptotic running time
\emph{classically}. Our ideas substantially
different and significantly shorter (than their work of 360 pages), in particular exploiting quantum computation to reduce the number of recursive invocations in
Luks's algorithm. We believe this provides an
independent perspective on fixed-parameter
tractability and potentially a new direction towards efficient quantum algorithms for $\GI$.}
\end{abstract}

\setcounter{tocdepth}{2}
{\footnotesize \tableofcontents}

\newpage 

\section{Introduction}

Given two graphs $X$ and $Y$, the graph isomorphism
problem ($\GI$) asks whether there exists a bijection
between their vertex sets that preserves adjacency.
Determining the computational complexity of $\GI$
is a longstanding open problem in theoretical computer
science. Although the problem lies in $\textsf{NP}$,
it is neither known to admit a polynomial-time algorithm
nor believed to be $\textsf{NP}$-complete.
A major breakthrough came in 2016, when
Babai~\cite{babai} gave a quasipolynomial-time
algorithm for $\GI$, which remains the best-known
running-time bound for general graphs. An important direction in the study of graph isomorphism
has been to understand how \emph{structural properties} of the
input graphs affect the complexity of the problem. One of the most natural such properties is the maximum
degree of the graph, i.e., the largest number of neighbours of a node. In 1982, Luks~\cite{luks82}
established that graph isomorphism for $n$-vertex graphs
of maximum degree $d$ can be solved in time $n^{O(d)}$,
which is polynomial time for every constant $d$.
Subsequent works~\cite{bkl,gns,hjr} have considerably improved the running time to $n^{O(\log d)}$. 
A longstanding open question, explicitly posed
by Downey and Fellows~\cite{downey1995,downey1999}, reiterated over the past three
decades~\cite{arvind2010hypergraph,das2010thesis,
bouland2012,otachi2014,lokshtanov2014,bulian2016,
gns,neuen2019thesis,groheneuen2021,klavik2021lists,
neuen2026survey},~is 
\begin{center}
\emph{Is there an algorithm for graph isomorphism running
in time $f(d)\cdot n^{O(1)}$ for a function $f$?}
\end{center}
Graph isomorphism has also been extensively studied
in the context of quantum computation, motivated
by its connection to the \emph{non-abelian hidden subgroup
problem}~\cite{eh99,ehk04,hrt03,gsvv04}. While the hidden subgroup framework has led to
prominent quantum algorithms, several
works have established \emph{limitations} of this approach
to graph isomorphism, including limitations of Fourier
sampling, measurements on coset states, and quantum
sieve algorithms~
\cite{mrs08,mr05,hmrrs10,mrs10,fimss}. Beyond this framework, quantum approaches
to $\GI$ have drawn on ideas from quantum
state generation~\cite{at07}, hidden shift
problems~\cite{cw07}, and quantum walks
\cite{gambler10,rudinger12} and quantized Markov chains~\cite{wt21,tw25}. 
Nevertheless, whether quantum computation can improve
upon the classical running time for
general graph isomorphism is~open.

\subsection{Main result}
Here we study quantum  $\FPT$ algorithms for graph isomorphism and show the following~result. 

\begin{theorem}
\label{thm:main}
Given two $n$-vertex graphs $X$ and $Y$ of maximum
degree at most $d\geq2$, there exists a quantum
algorithm that decides whether $X$ and $Y$ are
isomorphic in~time
$ d^{O(\log d)}\cdot   n^{O(1)}$ 
\end{theorem}
In particular, our algorithm solves graph isomorphism
in quantum polynomial time for graphs of maximum degree
$d=2^{O(\sqrt{\log n})}$.  We summarize the historical bounds here including our result.
\begin{table}[!ht]
    \centering
    \renewcommand{\arraystretch}{1.3}
    \setlength{\tabcolsep}{10pt}
    \begin{tabular}{|c|c|c|}\hline
        & Model & Running time \\\hline
        Luks (1982)~\cite{luks82}
            & Classical & $n^{O(d)}$ \\\hline
        Babai, Kantor, and Luks (1983)~\cite{bkl}
            & Classical & $n^{O(d/\log d)}$ \\\hline
        Babai (2016)~\cite{babai}
            & Classical & $2^{(\log n)^{O(1)}}$ \\\hline
        Grohe, Neuen, and Schweitzer (2018)~\cite{gns}
            & Classical & $n^{(\log d)^{O(1)}}$ \\\hline
        Hajiaghayi and JafariRaviz (2026)~\cite{hjr}
            & Classical & $n^{O(\log d)}$ \\\hline
        \textbf{This work}
            & Quantum & $d^{O(\log d)}\cdot \poly(n)$ \\\hline
    \end{tabular}
    \caption{Running-time  for graph
    isomorphism on $n$-vertex graphs of maximum
    degree $d$. }
    \label{tab:gi-comparison}
\end{table}
To prove this result, our approach is different from directly solving this
hidden subgroup problem. Our algorithm builds on two complementary lines of
work. The first is Luks's recursive approach to string
isomorphism, which we accelerate using quantum orbit
preparation and coherent state comparisons. This
already gives a quantum FPT algorithm with running
time $\poly(n,2^{d\log d})$. The second draws on
the structural techniques developed in the algorithms
of~\cite{babai,gns,hjr}, particularly the analysis of
primitive permutation groups and the use of smaller
permutation representations. The challenge is to
incorporate these techniques into our quantum
recursive framework without introducing a
dependence on $d$ in the exponent of $n$.
To this end, we extend our quantum reduction to
large alternating factors and develop consistency
reductions that allow us to substantially decrease
the permutation degree while preserving the
correlations between the actions on different
blocks. This combination leads to the
improved quasipolynomial dependence on $d$.

\subsection{Proof overview}

We first describe the classical framework underlying
our algorithm, identify its computational bottleneck,
and explain how quantum computation allows us to
overcome this bottleneck.

\subsubsection{Reducing graph isomorphism to string isomorphism}

Let $X$ and $Y$ be two simple undirected graphs on
vertex set $[n]$, and let $A_X,A_Y\in\{0,1\}^{n\times n}$
denote their adjacency matrices. We can equivalently
view these matrices as binary strings
$x,y:[n]\times[n]\to\{0,1\}$ of length $n^2$.
Every permutation $\pi\in S_n$ of the vertices induces
a permutation of the string positions through
$(i,j)\mapsto(\pi(i),\pi(j))$. Under this action,
\[
    (\pi x)(i,j)=x(\pi^{-1}(i),\pi^{-1}(j)).
\]
Thus, $X$ and $Y$ are isomorphic if and only if
there exists $\pi\in S_n$ such that $\pi x=y$. This motivates the more general problem of string
isomorphism.

\begin{definition}(String isomorphism)
Given two strings $x,y\in\F_2^m$ and a
permutation group $G\leq S_m$, specified by generators,
is there a permutation
$\pi\in G$ such that $\pi x=y$, where
$(\pi x)_i=x_{\pi^{-1}(i)}$?
\end{definition}

Graph isomorphism is therefore a special case of
string isomorphism with $m=n^2$, where $G\leq S_{n^2}$
is the group induced by the action of $S_n$ on ordered
pairs of vertices. Note that the difficulty of string
isomorphism arises from the restriction on the group
$G$: if $G=S_m$, two binary strings are isomorphic
if and only if they have the same Hamming weight. The above reduction does not exploit the maximum degree
$d$ of the input graphs, since the underlying group
is isomorphic to $S_n$, irrespective of $d$.

The first ingredient of Luks's algorithm~\cite{luks82,bl}
is a reduction from bounded-degree graph isomorphism
to a sequence of string isomorphism problems over
permutation groups whose structure reflects the degree
bound. 
The idea behind Luks's reduction is to explore a graph
layer by layer, starting from a distinguished vertex.
At each step, the algorithm maintains the automorphism
group of the subgraph explored so far and uses string
isomorphism to determine how these automorphisms extend
to the next layer. Since each vertex has at most $d$
neighbors, the additional permutation freedom at each
step is governed by symmetric groups on small sets. More precisely, Luks's reduction produces polynomially
many instances of the string stabilizer problem,
each of polynomial input length, over permutation
groups whose composition factors are isomorphic to
subgroups of $S_d$. In particular, every composition
factor has order at most $d!$. We will solve the more general problem of computing
all permutations in $G$ that map $x$ to $y$, which
we call the string transporter problem:
\[
    \Iso_G(x,y)=\{\pi\in G:\pi x=y\}.
\]
Although this set may contain exponentially many
permutations, it has a succinct representation.
Indeed, if $\pi_0x=y$ for some $\pi_0\in G$, then
$\Iso_G(x,y)=\pi_0G_x$, where
$G_x=\{\pi\in G:\pi x=x\}$ is the automorphism group of $x$ (also called stabilizer of $x$).
Thus, computing the transporter amounts to finding
one isomorphism and generators for the stabilizer. Throughout the paper, we let $L$ denote the explicit
input length of a string transporter instance and
$P$ denote an upper bound on the orders of the
composition factors of the underlying permutation
group. By Luks's reduction, an algorithm for string
transporters running in time $\poly(L,P)$ immediately
gives an algorithm for bounded-degree graph isomorphism
running in time $\poly(n,d!)$.

\subsubsection{Classical framework for string isomorphism}

We next describe the recursive structure of the
classical algorithm for computing string transporters.
The main idea is to reduce the original problem to
smaller instances of the same problem, either over
proper subgroups or on strings of shorter length.
We distinguish between two cases.

\noindent \textbf{Intransitive permutation groups.}
Suppose the string positions admit a nontrivial
partition $[m]=D\sqcup\overline D$ such that every
permutation in $G$ preserves both subsets setwise.
For example, such a partition can be obtained by
taking $D$ to be an orbit of $G$. Since $D$ is preserved by every permutation in $G$,
we can restrict the strings and the permutation group
to $D$ and recursively~compute
\[
    \Iso_{G|_D}(x|_D,y|_D).
\]
If this transporter is empty, then clearly
$\Iso_G(x,y)=\varnothing$. Otherwise, the recursive
call allows us to identify all permutations in $G$
satisfying the isomorphism constraint on $D$.
These permutations form a coset $\pi_0H$, where
$H$ is the subgroup of $G$ stabilizing $x$ on $D$. We then impose the isomorphism constraints on the
remaining positions while restricting ourselves to
permutations in $\pi_0H$. Repeating this procedure
allows us to recover the full transporter. 
Importantly, the actions of $G$ on its different
orbits need not be independent. Even if the strings
are isomorphic on each orbit individually, there
need not exist a single permutation in $G$ realizing
all these isomorphisms simultaneously. Maintaining
the full coset of candidate permutations ensures
that these correlations are preserved throughout
the recursion.

\noindent \textbf{Transitive permutation groups.}
Suppose instead $G$ acts transitively on the
string positions. In this case, there are no proper
nonempty subsets preserved by every permutation in
$G$, so the above reduction cannot be applied directly.
Instead, we consider a block system, namely a partition
\[
    [m]=B_1\sqcup\cdots\sqcup B_b,
    \qquad |B_i|=m/b,
\]
such that every permutation in $G$ permutes the blocks
among themselves. Let $N$ denote the subgroup of $G$ consisting of
permutations that preserve every block individually.
Then $N$ is a normal subgroup of $G$, and the quotient
$G/N$ describes the permutation action of $G$ on the
blocks themselves. The advantage of passing from $G$ to $N$ is that
every block is now an invariant subset. Using the
same coset-maintenance argument as in the intransitive
case, we can reduce a transporter computation over
$N$ to at most $b$ transporter computations on
strings of length $m/b$.
Thus, the recursion in the transitive case proceeds
in two steps:
\[
    \underbrace{\Iso_G(x,y)}_{\text{length }m}
    \longrightarrow
    \underbrace{\Iso_N(\widetilde x,\widetilde y)}
               _{\text{length }m}
    \longrightarrow
    \underbrace{\text{Transporters on blocks}}
               _{\text{length }m/b}.
\]
While the second step reduces the string length,
the first step does not. Moreover, the first step
may produce a large number of instances over $N$.
This is the main computational bottleneck that
our quantum algorithm addresses.

\textbf{The bottleneck in the classical recursion.}
More generally, suppose $K$ is a normal subgroup of
$G$, and let $q=|G/K|$. We assume access to an
algorithm $\mathcal A_K$ that computes string
transporters over $K$, and wish to construct an
algorithm $\mathcal A_G$ that computes transporters
over $G$. 
Let $\pi_1,\ldots,\pi_q$ be representatives of the
cosets of $K$ in $G$. Since every permutation in
$G$ can be written as $\sigma\pi_i$ for some
$\sigma\in K$ and $i\in[q]$, we have
\[
    \Iso_G(x,y)=
    \bigsqcup\nolimits_{i\in [q]}
    \Iso_K(\pi_i x,y)\pi_i.
\]
The classical algorithm therefore invokes
$\mathcal A_K$ separately on each of the $q$ pairs
of strings $(\pi_i x,y)$. Together with a similar
computation for the stabilizer, this allows us to
recover the full transporter using $O(q)$ recursive
invocations and $\poly(L,q)$ additional computation.
The distinction between these two costs is important.
The additional computation is performed locally at
the current step of the recursion. In contrast, each
invocation of $\mathcal A_K$ may itself involve a
large number of recursive computations. Consequently,
the number of recursive invocations multiplies as
we descend through the recursion. For example, in the transitive case, writing
$T (m)$ for the classical running time,
we obtain a recurrence of the form
\[
   T(m)
    \leq O(|G/N|)\cdot b\cdot T(m/b)
    +\poly(L,|G/N|).
\]
By choosing the block system appropriately and
applying structural results on primitive permutation
groups~\cite{BCP82}, one obtains the classical
running time of $n^{O(d)}$.
Our main quantum contribution is to substantially
reduce the number of recursive invocations in the
normal-subgroup reduction, while retaining the
ability to compute the full transporter.

\subsubsection{Quantum algorithm for string isomorphism}

Our quantum algorithm is related to the translating
coset problem introduced by Friedl et al.~\cite{fimss},
which generalizes both the hidden subgroup and hidden
translation problems. Their approach uses uniform
superpositions over group orbits to reduce problems
over a group to problems over a normal subgroup and
the corresponding quotient. In our setting, however, the computational requirements
are somewhat different. We can afford to perform
$\poly(L,q)$ gates to process the quotient, but we
cannot afford to make $q$ recursive invocations of
$\mathcal A_K$. Our objective is to reduce the latter
cost to $\polylog(q)$, even when the quotient is a
nonabelian simple group.

\textbf{Preparing quantum orbit states.}
For a string $x$, consider its orbit
$Kx=\{\sigma x:\sigma\in K\}$ under the action of $K$,
and define the corresponding quantum state
\[
    \ket{Kx}=
    \frac{1}{\sqrt{|Kx|}}
    \sum_{z\in Kx}\ket z.
\]
Since two orbits under the same group are either
identical or disjoint, we have $ \langle Kx|Ky\rangle =1$ if and only if  $\Iso_K(x,y)\neq\varnothing$. Thus, deciding whether two strings are isomorphic
under $K$ is equivalent to distinguishing two
identical quantum states from two orthogonal
quantum states. Our first observation is that we can prepare
$\ket{Kx}$ using only a constant number of coherent
invocations of $\mathcal A_K$. To see this, we first
prepare a uniform superposition over permutations
in $K$ and coherently apply them to $x$, obtaining
\[
    \frac{1}{\sqrt{|K|}}
    \sum_{\sigma\in K}\ket{\sigma}\ket{\sigma x}.
\]
This can be done efficiently using standard
permutation-group algorithms. The difficulty is that the two registers are
generally entangled. To disentangle them, we exploit
the fact that $\mathcal A_K$ computes the full
transporter rather than merely deciding string
isomorphism. For each $z\in Kx$, we coherently
compute a canonical permutation $\tau_z\in K$
satisfying $\tau_zx=z$. Whenever $\sigma x=z$,
we have $\tau_z^{-1}\sigma\in K_x$. By replacing $\sigma$ with
$\tau_z^{-1}\sigma$ and uncomputing the auxiliary
registers, we obtain the product state
\[
    \left(
        \frac{1}{\sqrt{|K_x|}}
        \sum_{\alpha\in K_x}\ket{\alpha}
    \right)
    \otimes
    \left(
        \frac{1}{\sqrt{|Kx|}}
        \sum_{z\in Kx}\ket z
    \right).
\]
The second register now contains the desired
orbit state $\ket{Kx}$.

\noindent \textbf{Reusing quantum orbit states.}
Recall that the classical reduction requires us to
determine whether $\Iso_K(\pi_i x,y)$ is nonempty
for each $i\in[q]$. Using quantum orbit states,
we can instead compare the states
$\ket{K(\pi_i x)}$ and $\ket{Ky}$.
At first glance, this appears to require preparing
$q$ different orbit states, thereby recovering the
same recursive overhead as in the classical algorithm.
However, the normality of $K$ allows us to obtain
all these states from a single orbit state.
Indeed, since $\pi_iK\pi_i^{-1}=K$, we have
\[
    \pi_i\ket{Kx}=\ket{K(\pi_i x)}.
\]
Applying $\pi_i$ to $\ket{Kx}$ simply involves
permuting its qubits and requires no recursive
computation. We can compare the resulting state with $\ket{Ky}$
using a swap test, which accepts with probability
$1$ if the states are identical and $1/2$ if they
are orthogonal. However, measuring the outcome of
the swap test may disturb the orbit states.
Preparing fresh states for every comparison would
again require $O(q)$ recursive invocations.

Our main quantum insight is that we can perform
all $q$ comparisons while reusing the same small
collection of orbit states. Instead of measuring
the outcome of a swap test, we perform several
swap tests coherently, copy the resulting decision
bit into an output register, and reverse the
computation.
Using $a$ copies of each orbit state, the resulting
procedure restores the original states exactly
when they are identical and to vector-norm error
$O(2^{-a/2})$ when they are orthogonal. Consequently,
choosing $a=O(\log q)$ suffices to perform all
$q$ comparisons with small cumulative error.
Thus, although we still examine every coset of
$K$ in $G$, we only need to prepare $O(\log q)$
orbit states. Since each orbit state requires a
constant number of coherent invocations of
$\mathcal A_K$, this substantially reduces the
recursive overhead.

\noindent \textbf{Recovering the full transporter.}
The above procedure identifies all cosets containing
an isomorphism from $x$ to $y$. If such a coset
exists, a single additional invocation of
$\mathcal A_K$ suffices to recover an isomorphism
$\pi_0\in G$.
 To recover the stabilizer $G_x$, we apply the same
comparison procedure with $y=x$. The cosets
containing elements of $G_x$ form a subgroup of
$G/K$. Since every group of order at most $q$
admits a generating set of size at most $\log q$,
only $O(\log q)$ additional recursive invocations
are required to lift these generators to $G_x$.
Together with generators for $K_x$, these give
generators for the full stabilizer $G_x$.
Combining these observations, we obtain a quantum
analogue of the classical normal-subgroup reduction:
we can compute $\Iso_G(x,y)$ using $O(\log q)$
ideal coherent invocations of $\mathcal A_K$ and
its inverse, together with $\poly(L,q)$ additional
gates.
There is one further subtlety. The algorithm
$\mathcal A_K$ is itself a bounded-error quantum
algorithm, whereas the above argument assumes
ideal coherent access to it. Amplifying every
recursive invocation to inverse-polynomial error
in the original input length could introduce an
overhead that multiplies across recursive levels.
We show that it instead suffices to control the
errors of the immediate recursive invocations
at each step. This preserves the constant success
probability of the algorithm while increasing the
recursive overhead only to $\polylog(q)$.

\subsubsection{Quantum $\FPT$ for graph isomorphism}
In the previous section, we described how quantum computation allows us to reduce the number of recursive calls to \(\mathcal A_K\) from \(O(q)\) to \(\operatorname{polylog}(q)\). We now explain how applying this quantum normal-subgroup reduction along a composition series yields an $\FPT$ algorithm for graph isomorphism.


\textbf{Exponential degree dependence.}
Recall that the classical transitive reduction
passes from $G$ to the subgroup $N$ preserving
each block individually. Although the order of
$G/N$ may be prohibitively large, its composition
factors have orders bounded by $P$.
 Rather than applying the quantum reduction directly
to $G/N$, we compute a composition series of
$G/N$ and lift it to a sequence of subgroups
\[
    G=H_0\triangleright H_1\triangleright
    \cdots\triangleright H_e=N.
\]
Let $q_i=|H_{i-1}/H_i|$ denote the order of the
$i$th composition factor. Applying the quantum
normal-subgroup reduction successively along this
sequence, the number of recursive invocations
required to pass from $G$ to $N$ is bounded by
\begin{align}
\label{eq:recursiveinvocations}
    \prod\nolimits_{i\in [e]}(1+\log q_i)^{O(1)}.
\end{align}
Moreover, since $q_i\leq P$ for every $i$, the
additional computation at each step is $\poly(L,P)$.
The remaining question is whether the product above
can be bounded independently of $P$ by a polynomial
in the number of blocks $b$. Using structural results
on the composition factors of primitive permutation
groups, we show that Eq.~\eqref{eq:recursiveinvocations} ist at most $b^{O(1)}$.
Consequently, the transitive reduction requires
only polynomially many recursive calls in
$b$, each on strings of length $m/b$. Combining
this with the intransitive reduction and carefully
accounting for coherent recursive calls,
we obtain a quantum algorithm for string
transporters running in time $\poly(L,P)$.
Applying Luks's reduction with $P=d!$ gives a
quantum algorithm for bounded-degree graph
isomorphism running~in~time
$    \poly(n,d!)=\poly(n,2^{d\log d})$. 
This already resolves the quantum analogue of the
classical fixed-parameter tractability question.

\textbf{Improving the dependence on the degree.}
While the above approach dramatically reduces the
number of recursive invocations in Luks's algorithm,
it still incurs polynomial overhead in the order of
each composition factor. In particular, directly
processing an alternating factor $A_d$ of order $2^{\Theta(d\log d)}$.
To improve this dependence, we draw inspiration
from the structural techniques developed in the
classical algorithms of~\cite{babai,gns,hjr}.
However, rather than directly adopting their recursive
strategies, we seek to exploit these techniques in
conjunction with our quantum reduction. The goal
is to simultaneously avoid enumerating large
alternating groups and substantially reduce the
permutation degree of the recursive instances.
Here, we achieve this by reducing an instance
on $m$ positions to polynomially many instances
on at most $\lceil m^{3/4}\rceil$ positions, with
additional computation polynomial in $m$ and
quasipolynomial in $d$.

\emph{Exploiting the structure of primitive groups.}
We establish a structural dichotomy for primitive
permutation groups whose composition factors are
isomorphic to subgroups of $S_d$, building on the
group-theoretic results underlying the algorithms
of~\cite{babai,gns}. Either the group has sufficiently
few large alternating composition factors, or its
action admits a faithful permutation representation
on substantially fewer letters. In the former case,
we extend the quantum reduction from earlier to
process alternating factors without enumerating
their elements. In particular, for a subgroup of
$S_r$, we split the underlying letters into two
halves and recursively process the corresponding
actions, reducing the overhead from $r^{O(r)}$
to $2^{O(r)}$. A subtlety here is that the recursive
inputs are themselves quantum orbit states, so we
must account for the number of independent copies
required and their restoration across successive
comparisons. In the latter case, we exploit the
smaller permutation representation directly.

\emph{Reducing the permutation degree.}
Consider a maximal chain of invariant partitions
of the original domain and the first refinement
containing at least $\sqrt m$ blocks. The preceding
partition contains fewer than $\sqrt m$ blocks,
while each block in the refined partition contains
at most $\sqrt m$ positions. The action of a parent
stabilizer on its children is primitive. Depending
on which alternative of the above dichotomy holds
for this primitive action, we choose either the
parent or the child partition. This allows us to
control both the cost of local transporter
computations and the permutation degree required
to describe the action on the blocks.

\emph{Preserving correlations across blocks.}
The main difficulty with this strategy is that
the permutation actions on different blocks need
not be independent. We first compute the local
transporters between individual blocks. Computing
the full transporter then amounts to determining
which local solutions can be realized simultaneously
by a single permutation. We approach this problem
by successively passing to quotients by normal
subgroups of the block kernel. Passing to a quotient
relaxes the isomorphism constraints by allowing
independent corrections on different blocks.
Recovering the original constraints requires
determining whether these corrections can be
chosen~consistently.

When the normal subgroup is elementary Abelian,
we reformulate the consistency problem as a
\emph{transporter problem under an affine group action}.
We then exploit the structure of the associated
linear representation to reduce it to smaller
comparisons. In the nonabelian case, we use the
structure of minimal normal subgroups and subdirect
products of simple groups to express consistency
in terms of compatibility between isomorphisms
of individual factors. In particular, specifying
the isomorphism on one factor determines the
remaining isomorphisms within its connected
component. The important property of both reductions is that
each resulting local comparison depends only on
the action on the blocks and the action on one
original block. Maintaining this property throughout
the successive quotient reductions allows us to
impose the global isomorphism constraints without
carrying the entire original permutation domain
into the recursive computations.

Combining these reductions  with a
generalization of string isomorphism  yields the~recurrence
\[
    T(m,d)\leq m^{O(1)}
    T(\lceil m^{3/4}\rceil,d)
    +m^{O(1)}d^{O(\log d)},
\]
whenever $m>d^C$  for some constant $C$. For smaller instances,
we use a classical quasipolynomial-time algorithm.
The crucial feature of this recurrence is that
the permutation degree decreases from $m$ to
$m^{3/4}$, rather than merely by a constant
factor. Consequently, the logarithms of the
permutation degrees along any recursive path
sum to $O(\log m)$, and the multiplicative
recursive overhead remains polynomial in $m$,
independently of $d$. Together with Luks's
reduction, this yields the desired running time
$\poly(n)\cdot d^{O(\log d)}$.
\subsection{Future work and AI statement}

Our work raises several questions that we discuss below.

\begin{enumerate}
    \item \emph{\textbf{Classical fixed-parameter tractability.}}
    The main quantum improvement in our algorithm comes
    from preparing orbit states and reusing them to solve
    several string isomorphism instances within Luks's
    recursion. Can this approach be dequantized, or is
    the ability to reuse quantum information essential
    to obtaining an $\FPT$ algorithm?

    \item \emph{\textbf{Improving the quantum running time.}}
    Can we improve the quasipolynomial dependence on $d$
    in our algorithm? In particular, is there a quantum
    algorithm for graph isomorphism running in time
    $\poly(n)\cdot d^{O(\log\log d)}$?
    More ambitiously, can the dependence on $d$ be made
    polynomial, thereby placing general graph isomorphism
    in $\textsf{BQP}$?

    \item \emph{\textbf{Further quantum $\FPT$ algorithms.}}
    The study of fixed-parameter tractability in the
    quantum setting remains relatively unexplored.
    Are there other longstanding open questions in
    parameterized complexity that admit affirmative
    answers in the quantum setting?
    A natural candidate is the hidden subgroup problem
    over nilpotent groups, parameterized by their
    nilpotency class $c$. Can one obtain a quantum
    algorithm with running time $f(c)\cdot\poly(n)$?

    \item \emph{\textbf{Quantum speedups for recursive algorithms.}}
    A central feature of our algorithm is that quantum
    information obtained from a recursive computation
    can be reused to solve several related instances,
    without invoking the recursive algorithm separately
    on each instance. Can this idea be exploited more
    generally to speed up classical recursive algorithms?

\end{enumerate}

\paragraph{AI statement.}
The motivation for this work started earlier this
year, when the first author began exploring, with
GPT-5.6, whether quantum techniques could improve
Babai's graph isomorphism algorithm~\cite{babai}.
Our initial goal was relatively modest: to improve
the exponent in the quasipolynomial running time.
We suggested several possible directions, drawing
inspiration from earlier quantum approaches to
graph isomorphism, including quantum walks,
quantum state preparation and comparison, and
techniques from the hidden subgroup and hidden
translation frameworks. While these initial
explorations did not yield substantial progress,
they led us to the longstanding open question
of fixed-parameter tractability of bounded-degree
graph isomorphism.

Our first significant progress came through
interactions with Astra 6.2, when we shifted our
attention from Babai's algorithm to the recursive
structure of Luks's algorithm. We proposed several
quantum techniques, including coherent swap tests,
nondestructive amplitude estimation, and ideas
from the hidden translation problem. Building on
these suggestions, the model played a substantial
role in developing the technical arguments,
identifying obstacles, and refining the recursive
reductions. This led to a quantum FPT algorithm
with running time $\poly(n,2^{d\log d})$. 

Although this resolved the quantum analogue of
the classical FPT question, the dependence on
$d$ remained unsatisfactory. We subsequently
directed the models to revisit the algorithms
of~\cite{babai,gns,hjr}, with the aim of understanding
which structural ingredients allowed these algorithms
to achieve quasipolynomial running times even for
large $d$. Through several rounds of proposing
ideas, developing technical arguments, and
identifying and correcting gaps, our interactions
with Astra 6.3 led to the approach for improving
the dependence on $d$ to $d^{O(\log d)}$.

We have entirely rewritten the LLM-generated material and simplified the algorithm to improve the clarity and conciseness 
of the exposition.  We take full responsibility 
for the results presented here and for any
remaining errors. We had a human+AI-generated version on December 11th, potentially in parallel with~\cite{github26} (albeit their result is stronger since its classical, but \emph{significantly more technical}). Given the shorter timeline for preparing this
manuscript, we plan to further improve the exposition
of Sections~\ref{sec:abelian} and~\ref{sec:nonabelian}
in a subsequent revision. We note that the consistency
reductions in these sections rely entirely on classical
group-theoretic techniques.

\section{Preliminaries}
\textbf{Notation.} 
Throughout this paper, we will work in the ambient space of $\FF_2^n$. For $n \in \mathbb{N}$, we define $[n]:= \{1,2,\ldots,n\}$. Let $\Omega$ be a finite set. For $D \subseteq \Omega$, we write $\overline{D} = \Omega \setminus D$ and $\Omega = D \sqcup \overline{D}$ where $\sqcup$ denotes the disjoint union. We denote the restriction of a function $f$ to $D$ by $f|_D$. In this work, we will work with graphs $\calG$ with $n$ number of vertices and $d$ as the maximum degree of the graph. Often, we will use $V(\calG)$ to denote the set of vertices of the graph and $E(\calG)$ as its edges.

\textbf{Permutation groups.}
For a finite set $\Omega$, we denote $\Sym(\Omega)$ as the
symmetric group of all permutations of $\Omega$. When
$\Omega=[n]$, we write $S_n=\Sym([n])$, and let $A_n$
denote the alternating group of even permutations in $S_n$.
Given $m$ many permutations $\pi_1,\ldots,\pi_m\in\Sym(\Omega)$,
we write $G=\langle\pi_1,\ldots,\pi_m\rangle$ for the
subgroup generated by these permutations. We compose
permutations from right to left i.e., $(\pi \sigma)(v) = \pi(\sigma(v))$ and denote the identity permutation by $\id$. Given a permutation group $G$ on $\Omega$, its \textit{permutation degree} is the smallest $S_r$, with $r \leq \vert \Omega\vert$, that $G$ faithfully embeds into. This can be much smaller than $\vert \Omega \vert$. For example, take $\Omega$ to be subsets of size $1\leq k\leq m$ of $[m]$ and $G$ all permutations of the subsets. While there are many such subsets, the group action is entirely determined by how it permutes $[m]$.

\textbf{Group action.}
An action of a group $G$ on a finite set $\Omega$ assigns
to each $\pi\in G$ a permutation of $\Omega$, satisfying
$\id v=v$ and $(\pi\sigma)(v)=\pi(\sigma v)$ for every
$\pi,\sigma\in G$ and $v\in\Omega$. A permutation group
on $\Omega$ also acts naturally on ordered pairs and
subsets of $\Omega$, via
\[
    \pi(u,v)=(\pi u,\pi v),\qquad
    \pi D=\{\pi v:v\in D\}.
\]
We define the orbit of $v \in \Omega$ as the set of all points reachable from $v$ using permutations in $G$, which we denote by $Gv$. We also define the stabilizer of $v\in\Omega$ under $G$ as the set of permutations that leaves $v$ unchanged, and denoted by $G_v$. Particularly, the orbit and stabilizer of $v \in \Omega$ then have the following expressions
\begin{equation}\label{eq:def_orbit_stabilizer}
Gv=\{\pi v:\pi\in G\},\qquad
    G_v=\{\pi\in G:\pi v=v\}.
\end{equation}
From the orbit-stabilizer theorem~\cite{dummit2004abstract}, we have that $|G| = |Gv|\cdot |G_v|$. Moreover, the orbits of $G$ partition $\Omega$. Indeed, if $w = gv$ then $v = g^{-1}w$. Thus, any point reachable from $v$ is also reachable from $w$ and hence $Gv = Gw$. Thus, it follows that two orbits sharing a point coincide and noting that every point belongs to its own orbit since $\id$ fixes it gives the stated claim. 

We will say that $G$ acts \emph{transitively} on a non-empty set $\Omega$ if for every $u,v \in \Omega$, there is a $g \in G$ such that $gu = v$ or equivalently $Gv = \Omega, \forall v \in \Omega$. Otherwise, the action is \emph{intransitive}.

\textbf{Restricting the action to a subset.} For $D \subseteq \Omega$, we define the setwise and pointwise stabilizers of $D$, denoted as $G_{\{D\}}$ and $G_{(D)}$, respectively as
\begin{equation}\label{eq:def_restricted_stabilizers}
     G_{\{D\}}=\{\pi\in G:\pi D=D\},\qquad G_{(D)}=\{\pi\in G:\pi v=v\text{ for every }v\in D\}.
\end{equation}
We say that $D$ is \emph{$G$-invariant} if $\pi D=D$ for all $\pi\in G$, or equivalently, if $D$ is a union of orbits of $G$. In this case, we can restrict every permutation in $G$ to $D$. We denote the resulting permutation group by $G|_D=\{\pi|_D:\pi\in G\}$. Note that two distinct permutations in $G$ may induce the same permutation on $D$.

\subsection{Cosets, quotient groups and composition factors}
\label{sec:prelim-quotients}
\textbf{Cosets and quotient groups.}
For $H\le G$ and $\pi\in G$, we will call $\pi H=\{\pi\sigma:\sigma\in H\}$ and
$H\pi=\{\sigma\pi:\sigma\in H\}$ as a left and a right coset of $H$, respectively.
We write $G/H$ for the set of left cosets. We define the \emph{index} of $H$ in $G$, denoted by $[G:H]$, and defined as the number of sets that $G$ can be partitioned into in terms of cosets of $H$ i.e., $[G:H]=|G|/|H|$.   We say that a subgroup $K\le G$ is \emph{normal}, which we denote by $K\lhd G$, if $\pi K\pi^{-1}=K$ for all $\pi\in G$. In this case, $\pi K=K\pi$ and the cosets form the \emph{quotient group} $G/K$ under $(\pi K)(\sigma K)=(\pi\sigma)K$. Additionally, we define the \emph{socle} of a finite group $G$, denoted $\operatorname{Soc}(G)$, as the subgroup generated by all its minimal nontrivial normal subgroups.

\textbf{Homomorphisms.}
A map $\rho:G\to H$ is a \emph{homomorphism} if $\rho(\pi\sigma)=\rho(\pi)\rho(\sigma)$
for all $\pi,\sigma\in G$. We define its image as $\rho(G) :=\{\rho(\pi):\pi\in G\}$ and its kernel as $\ker\rho :=\{\pi\in G:\rho(\pi)=1\}$ which is a normal subgroup of $G$. An injective homomorphism is an \emph{embedding}, denoted by $G\hookrightarrow H$. We say that an action is \emph{faithful} if the corresponding homomorphism $G\to\Sym(\Omega)$ is injective. Finally, we write $G\cong H$ if there is a bijective homomorphism,
also called an \emph{isomorphism}, from $G$ to $H$. In other words, we can relabel the elements of $G$ by those of $H$ while preserving multiplication. By the first isomorphism theorem~\cite{dummit2004abstract},
if $\rho:G\to H$ has kernel $K$, then
$G/K\cong\rho(G)$.

\textbf{Lifting permutations.}
If $D$ is $G$-invariant, the restriction homomorphism $\rho(\pi)=\pi|_D$ has
kernel $G_{(D)}$. Thus, $G/G_{(D)}\cong G|_D$. Given $\bar\pi\in G|_D$, any $\pi\in G$ with
$\pi|_D=\bar\pi$ is called a \emph{lift} of $\bar\pi$. All its lifts form the coset $\pi G_{(D)}$. More generally, suppose a recursive invocation returns a coset $\bar\pi C$ in the image of a
homomorphism $\rho:G\to H$, where $C=\langle\bar\sigma_1,\ldots,\bar\sigma_r\rangle$. Choose
any lifts $\pi,\sigma_1,\ldots,\sigma_r$ of $\bar\pi,\bar\sigma_1,\ldots,\bar\sigma_r$. Then
\begin{equation}\label{eq:lift-coset}
 \rho^{-1}(\bar\pi C)=\pi\,\rho^{-1}(C)
 =\pi\langle\ker\rho,\sigma_1,\ldots,\sigma_r\rangle .
\end{equation}
Indeed, every element of $\rho^{-1}(C)$ has the same image as some product of the $\sigma_i$
and their inverses. It therefore differs from this product by an element of $\ker\rho$.

\textbf{Composition factors.}\label{sec:prelim-cap}
A nontrivial group is \emph{simple} if its only normal subgroups are itself and the trivial
group. A \emph{composition series} of $G$ is a sequence $G=H_0\rhd H_1\rhd\cdots\rhd H_e=\{1\}$
in which each $H_i$ is normal in its immediate predecessor $H_{i-1}$ and each quotient
$H_{i-1}/H_i$ is simple. These quotients are called the \emph{composition factors} of $G$.

\begin{theorem}[Jordan--H\"older {\cite{dummit2004abstract}}]\label{thm:jordan-holder}
Every finite group has a composition series. Any two composition series of the same group
have the same length and, up to isomorphism and reordering, the same composition~factors.
\end{theorem}

We denote the above multiset as $\Comp(G)$. Also, we have 
$|G| = \prod_{i=1}^e [H_{i-1} : H_i] = \prod_{S \in \Comp(G} |S|,$ 
where $e \leq \log |G|$ since each factor has order atleast two. 
For $P \geq 2$, we say that $G$ has $\compcap P$ if $|S|\le P$ for all $S\in\Comp(G)$. The order of a group of $\compcap P$ however can be arbitrarily large. For instance, the group generated by $r$ disjoint transpositions has order $2^r$ and all of its composition factors have order $2$.  For $d \geq 2$, we denote by $\Gamma_d$ the class of finite groups $G$ for which every composition factor embeds in $S_d$. Equivalently, each factor admits a faithful action on at most $d$ points. In particular, these groups have $\compcap d!$. The converse  is not true. Consider $d=3$. The cyclic group of order $5$ has $\compcap 3! = 6$ and cannot embed in $S_3$ since $S_3$ has no element of order~five. 


\begin{lemma}\label{lem:cap}
Let $K\lhd G$. Then $\Comp(G)=\Comp(K)\uplus\Comp(G/K)$, where $\uplus$ adds multiplicities. Both the class of groups of $\compcap P$ and the class $\Gamma_d$ are closed under taking subgroups, quotients and extensions. 
\end{lemma}
In the above theorem, by closure under extensions, we mean that if $K$ and $G/K$ belong to the class, then so does $G$.

\textbf{Transporters.}
Suppose $G$ acts on a set $X$. For $x,y\in X$, we define the \emph{transporter}
from $x$ to $y$ to be the set
\begin{equation}\label{eq:def_transporter}
\Iso_G(x,y)=\{\pi\in G:\pi x=y\}.  
\end{equation}
In particular, $\Iso_G(x,x)=G_x$. If $y\notin Gx$, the transporter is empty. Otherwise, fix any $\pi_0\in G$ such that $\pi_0x=y$. Since $\pi x=y \Leftrightarrow \pi_0^{-1}\pi\in G_x \Leftrightarrow  \pi\pi_0^{-1}\in G_y$, 
we have $\Iso_G(x,y)=\pi_0G_x=G_y\pi_0$. We can thus represent the set $\Iso_G(x,y)$ by a representative $\pi_0$ and the stabilizer $G_x$.
\subsection{Standard computational tools}

Fix an ordering $v_1<\cdots<v_m$ of $\Omega$ and
identify $v_i$ with $i\in[m]$. When $\Omega=[m]$,
we use the natural order. We will work with the \emph{lexicographic
order} on $S_m$ which is the induced order on the lists
$(\pi(1),\ldots,\pi(m))$. In this ordering, at the first position
where two permutations differ, the one with the
smaller image comes first.
 A \emph{base} for $G$ is a sequence of points whose
pointwise stabilizer is trivial. For $G\leq S_m$,
we can use the entire sequence $1,\ldots,m$ as a
base. The corresponding \emph{stabilizer chain} is
\[
    G=G^{(0)}\geq G^{(1)}\geq\cdots
    \geq G^{(m)}=\{\id\},\qquad
    G^{(i)}=\{\pi\in G:\pi(v_j)=v_j
    \text{ for }j\leq i\}.
\]
A set $S$ is a \emph{strong generating set} if
$S\cap G^{(i)}$ generates $G^{(i)}$ for every $i$,
and a set $T_i$ is a \emph{transversal} if it
contains exactly one representative of each left
coset of $G^{(i)}$ in $G^{(i-1)}$.
The deterministic polynomial-time Schreier--Sims
algorithm computes such a strong generating
set~\cite{furst1980polynomial,luks1993polynomial,
seress2003permutation}.

We also make use of \emph{chief series}, which are
maximal chains
\[
    G=H_0\rhd H_1\rhd\cdots\rhd H_e=\{\id\}
\]
in which every $H_i$ is normal in $G$.
The successive quotients $H_{i-1}/H_i$ are called
\emph{chief factors}. Unlike composition factors,
chief factors need not be simple, but each is a
direct product of isomorphic simple groups. 

We recall a few additional notions that we will need later. The normal closure of a set in $G$ is the smallest normal subgroup of $G$ containing it. The derived series starts with $G^{[0]}=G$ and is given by $G^{[i+1]}=[G^{[i]},G^{[i]}]$, where $[H,H]$ is generated by the commutators $aba^{-1}b^{-1}$ with $a,b\in H$. A group is solvable if this series reaches the trivial group and perfect if $[G,G]=G$. The solvable radical $\operatorname{Rad}(G)$ is the largest solvable normal subgroup of $G$.

For $D\le G$, its normalizer is $N_G(D)=\{g\in G:gDg^{-1}=D\}$ and its centralizer is $C_G(D)=\{g\in G:gd=dg\text{ for all }d\in D\}$. We write $Z(G)=C_G(G)$ for the center. A Sylow $p$-subgroup of $G$ has order equal to the largest power of the prime $p$ dividing $|G|$.

The following theorem summarizes the standard
permutation-group algorithms used throughout
this paper.
\begin{theorem}[{\cite[Section~3.1,
Chapters~4--6]{seress2003permutation}}]
\label{thm:group-algorithms}
\label{fact:chain}
\label{cor:explicit-actions}
\label{lem:luks-series}
Let $G\leq S_m$ be a permutation group specified
by generators. The following operations can be
performed in time polynomial in the input length.
\begin{enumerate}
    \item Compute $|G|$, test membership
    in $G$, and reduce given generating set to $\leq \floor{\log |G|}$ generators.

    \item Compute the orbits of $G$ and generators for the pointwise stabilizers of a given subset of $[m]$.

    \item Compute a strong generating set and
    transversals $T_1,\ldots,T_m$ for the stabilizer
    chain of $G$. For these transversals,
    \begin{equation}\label{eq:transversal-sizes}
    |T_i|=[G^{(i-1)}:G^{(i)}]\leq m, \quad |G|=\prod_{i=1}^m|T_i|.    
    \end{equation}
    Every $\pi\in G$ has a unique
    decomposition $\pi=\tau_1\cdots\tau_m$,
    where $\tau_i\in T_i$, which can be recovered
    in polynomial time.

    \item Given an action $\rho:G\to S_b$ specified
    by the images of the generators of $G$, compute
    its orbits and find permutations in $G$ mapping
    one point to another in the same orbit.
    Compute pointwise stabilizers under this action,
    generators for its image and kernel, lift
    elements of $\rho(G)$ to $G$, and compute
    preimages of subgroups and cosets in $\rho(G)$.

    \item Compute composition series, chief series,
    normal closures, the solvable radical, and
    the socle of $G$, together with generators
    for the resulting subgroups.

    \item Given a nontrivial normal subgroup
    $N$ of $G$, find a minimal nontrivial normal
    subgroup of $G$ contained in $N$.

    \item Identify the isomorphism type of a simple
    permutation group, compute Sylow subgroups,
    and find the normalizer in $G$ of a Sylow
    subgroup of a normal subgroup of $G$.
\end{enumerate}
\end{theorem}
Let us give some insight into how the algorithm for Theorem~\ref{thm:group-algorithms}$(iii)$ proceeds and why we have the corresponding guarantee. To construct $T_i$, we use the following observation. Two elements of $G^{(i-1)}$ belong to the same left coset of $G^{(i)}$ if and only if they agree on $i$. Thus,
to construct $T_i$, we can use the generators in $S\cap G^{(i-1)}$ to find the orbit of $i$, recording one permutation taking $i$ to each point reached. Eq.~\eqref{eq:transversal-sizes} is a consequence of the orbit--stabilizer theorem.

To recover the decomposition, we start with $\sigma=\pi$ where $\pi$ is the given input. At step $i$, choose the unique $\tau_i\in T_i$ such that $\tau_i(i)=\sigma(i)$ and replace $\sigma$ by $\tau_i^{-1}\sigma$. If $\pi\in G$, then $\sigma$ belongs to $G^{(i-1)}$ before this step and to $G^{(i)}$ afterwards. Thus, each choice is forced. If no such $\tau_i$ exists, then $\pi\notin G$. Otherwise, after $m$ steps the remaining permutation fixes every point, so $\pi=\tau_1\cdots\tau_m\in G$. This procedure is also called \emph{sifting}. Conversely, choosing the $\tau_i$ independently and uniformly from $T_i$ gives a uniform
permutation $\tau_1\cdots\tau_m$ in $G$.

\textbf{Canonical representations of cosets.}
Since the same coset can be represented by
different representatives and generating sets,
we require a canonical encoding that allows
us to compare cosets by comparing their
representations.

\begin{lemma}[Least coset representative
{\cite[Lemma~A.4]{allender2018minimum}}]
\label{lem:least-coset}
Given $\pi\in S_m$ and generators of $H\leq S_m$,
we can compute the lexicographically least
permutation in $\pi H$ in polynomial time.
\end{lemma}

A representative alone does not determine the coset:
for instance, the identity is the least element of
every subgroup of $S_m$. However,
by~\cite[Lemma~6.2]{allender2018minimum}, we can
also compute a canonical generating set for $H$
in polynomial time. Combining these two results
gives the following.

\begin{lemma}
\label{lem:canonical}
Given $\pi\in S_m$, generators of $H\leq S_m$,
we can compute in polynomial time a polynomial-length
encoding of $\pi H$ that depends only on the coset
and the fixed ordering of the~points.
\end{lemma}

We shorten the canonical generating set by scanning
it in order and discarding any permutation generated
by the preceding retained permutations. Each retained
permutation at least doubles the order of the
generated subgroup, so at most
$\lfloor\log(m!)\rfloor$ permutations are retained.
The shortened list remains canonical.
For a nonempty transporter, we record its least
representative, the length of the shortened list,
and the list itself, padding it with zeros to
$\lfloor\log(m!)\rfloor$ slots. A flag distinguishes
the empty transporter, whose remaining bits are zero.
We denote the resulting encoding of a coset $C$ by
$\operatorname{enc}(C)$. For fixed $m$, all encodings
have the same length, using $O(m^2\log^2 m)$ bits.

\textbf{Computations in quotient groups.}
In addition to computations over permutation groups,
we will need to perform analogous operations over
their quotients without enumerating the quotient~elements. We represent elements of $G/K$ by lifts in $G$ and subgroups of $G/K$ by generators of their full preimages in $G$.

\begin{theorem}[{\cite[Section~4]{siKL}}]
\label{thm:quotient-algorithms}
Let $K\trianglelefteq G\leq S_m$, with both groups
specified by generators. The following operations
in $G/K$ can be performed in polynomial time:
\begin{enumerate}
    \item Compute intersections of subgroups when
    one normalizes the other, and compute
    centralizers of normal subgroups.

    \item Compute composition series, chief series,
    derived series, the solvable radical, and
    the socle.

    \item Identify simple groups, construct
    faithful permutation representations of
    composition factors.

\end{enumerate}
\end{theorem}

Let $\rho:G\to S_b$ be an explicitly given action
with kernel $N$. Using Theorem~\ref{thm:group-algorithms},
we compute a composition series
$Q=Q_0\rhd\cdots\rhd Q_e=\{\id\}$ of $Q=\rho(G)$
and generators for each $H_i=\rho^{-1}(Q_i)$.
This gives a series
\[
    G=H_0\rhd H_1\rhd\cdots\rhd H_e=N,
    \qquad H_{i-1}/H_i\cong Q_{i-1}/Q_i,
\]
whose successive quotients are simple.
In contrast, the subgroups in a stabilizer chain
need not be normal in their predecessors.

\begin{lemma}
\label{lem:quotient-enumeration}
Suppose $K\lhd G$ and are given by
generators. In time $\poly(L,|G/K|)$, we can compute
representatives of all cosets of $K$ in $G$ and the
multiplication table of $G/K$. Within the same
time bound, we can find at most
$\lfloor\log|U|\rfloor$ generators for any explicitly
listed subgroup $U\leq G/K$.
\end{lemma}

\begin{proof}
Enumerate the cosets by traversing the quotient
using the generators of $G$ and testing equality
of cosets via membership in $K$. The same test
gives the multiplication table. Greedily retaining
elements of $U$ outside the subgroup generated
so far at least doubles its order with each~addition.
\end{proof}

\textbf{Linear and affine actions.}
We next collect some computational results concerning
linear and affine group actions, which we will use
to impose consistency constraints across blocks
in Section~\ref{sec:improveddegree}. A linear representation of $G$ on $\mathbb F_q^a$ is a homomorphism $\rho:G\to\operatorname{GL}(a,q)$, specified by the matrices of the generators. It is irreducible if the space is nonzero and has no proper nonzero invariant subspace. It is absolutely irreducible if it remains irreducible over an algebraic closure.

\begin{theorem}[Computing invariant subspaces
{\cite{ronyai90}}]
\label{thm:invariant-subspaces}
Given matrices $A_1,\ldots,A_r\in\F_q^{a\times a}$,
there is a randomized polynomial-time algorithm
that finds a nonzero proper subspace invariant
under every $A_i$, if one exists, and otherwise
determines that the action is irreducible.
\end{theorem}

\begin{theorem}[{\cite[Lemmas~3.14--3.16]
{luks2011polynomial}}]
\label{thm:linear-algorithms}
Given a permutation group $G$ and a linear
representation of $G$ over $\F_q$, the following
operations can be performed in time polynomial
in the input length, the permutation degree, representation
dimension and $q$:
\begin{enumerate}
    \item Test equivalence of two representations
    and construct an isomorphism, if one exists.

    \item Given an irreducible representation and
    a normal subgroup $N$ of $G$, compute its
    decomposition into isotypic components under
    $N$, i.e., sums of isomorphic irreducible
    submodules. By Clifford's theorem, the
    restriction to $N$ is completely reducible
    and these components are permuted transitively
    by $G$.

    \item Compute the kernel of the representation.
\end{enumerate}
\end{theorem}

An \emph{affine action} on a vector space is an
action in which each group element acts by a
linear transformation followed by a translation.

\begin{theorem}[{\cite[Proposition~3.17]
{luks2011polynomial}}]
\label{thm:solvable-affine}
Let $G\leq S_m$ be a solvable permutation group
with an explicitly given affine action on $\F_q^a$.
The transporter between two vectors can be computed
in time polynomial in the input length, $a$ and $q$.
\end{theorem}
An elementary abelian group is a direct product of cyclic groups of the same prime order $\ell$, which we identify with a vector space over $\mathbb F_\ell$. If $G$ acts on the indices and values of a list $x$, its action on the list is given by $(gx)_{g(i)}=g x_i$. 

\textbf{Structural results.}
Finally, we recall some results concerning the
representations of groups built from nonabelian
simple groups. We will also write $\operatorname{Aut}(G)$ for the group of automorphisms of $G$. A diagonal subgroup on isomorphic factors $S_i$, $i\in T$, consists of tuples $(\phi_i(s))_{i\in T}$ as $s$ ranges over a single group $S$, for fixed isomorphisms $\phi_i:S\to S_i$.

\begin{theorem}
\label{thm:product-representations}
The following hold:
\begin{enumerate}
    \item If $G$ is the product of pairwise commuting
    subgroups, then every absolutely irreducible
    representation of $G$ over a finite field is
    a tensor product of absolutely irreducible
    representations of these subgroups
    \cite[Lemma~2.2]{holttracey2022}.

    \item If $G\leq\GL(a,q)$ acts irreducibly and
    $G/Z(G)$ is a direct product of $t$ nonabelian
    simple groups, then $a\geq 2^t$
    \cite[Lemma~5.3]{luks2011polynomial}.
\end{enumerate}
\end{theorem}

\begin{theorem}[{\cite[Corollary~3.19 and
Lemmas~3.20--3.21]{luks2011polynomial}}]
\label{thm:automorphism-representation}
Given a nonabelian simple group $S$, specified
as a quotient of a permutation group, a faithful
permutation representation of $\Aut(S)$ of
polynomial degree can be computed in polynomial
time. The same holds for direct products of
isomorphic nonabelian simple groups, given their
simple direct factors and isomorphisms between~them.
\end{theorem}

\begin{theorem}[Scott's lemma,
{\cite[Proposition~2.2]{bls97}}]
\label{thm:scott}
Let $S_1,\ldots,S_t$ be nonabelian simple groups
and let $H\leq S_1\times\cdots\times S_t$ project
onto every $S_i$. Then $H$ is a direct product
of diagonal subgroups on disjoint collections
of isomorphic factors.
\end{theorem}

\section{From Graph Isomorphism to String Isomorphism}
\label{sec:gi-to-si}

We first recall the reduction from bounded-degree
graph isomorphism to the string stabilizer problem
due to Luks~\cite{luks82,bl}, which we will use as a
black box. Recall that a permutation group
$G\leq S_m$ acts on strings $x\in\{0,1\}^m$
by $(gx)_i=x_{g^{-1}(i)}$.  The reduction goes via two string problems defined as string stabilizer problem and string transporter problem that we define below.

\begin{definition}[String stabilizer problem]
Given a string $x\in\{0,1\}^m$ and a permutation
group $G\leq S_m$ specified by generators, compute
a generating set for
$    G_x=\{\pi\in G:\pi x=x\}.$
\end{definition}

The following theorem shows that bounded-degree
graph isomorphism reduces to polynomially many
instances of this problem over permutation groups
with restricted composition factors.

\begin{theorem}[\cite{luks82,bl}]
\label{thm:luks-reduction}
Let $X$ and $Y$ be two graphs on $n$ vertices, each
of maximum degree $d$. There is a deterministic
algorithm that decides whether $X$ and $Y$ are
isomorphic using $n^{O(1)}$ adaptive calls to a string
stabilizer oracle. Each oracle call is specified by
an instance $(x_i,G_i)$, where
$x_i\in\{0,1\}^{m_i}$ and
$G_i=\langle g_{i,1},\ldots,g_{i,r_i}\rangle
\leq S_{m_i}$ is specified by generators.
 Each instance satisfies $m_i,r_i\leq n^{O(1)}$,
and every composition factor of $G_i$ is isomorphic
to a subgroup of $S_d$ and hence has order at most $d!$.
The algorithm performs $n^{O(1)}$ additional computation.
\end{theorem}

We will solve the more general string transporter
problem.

\begin{definition}[String transporter problem]
Given two strings $x,y\in\{0,1\}^m$ and a
permutation group $G\leq S_m$ specified by
generators, compute $\Iso_G(x,y)$.
\end{definition}

Although $\Iso_G(x,y)$ may contain exponentially
many permutations, it admits a succinct representation.
If $\Iso_G(x,y)$ is nonempty, then
$\Iso_G(x,y)=\pi_0G_x$, where $\pi_0x=y$.
Thus, computing the transporter means returning
either the empty set or a representative $\pi_0$
together with generators for $G_x$. Throughout, we write $L$ to denote the total explicit
input length of the problem under consideration.
For an instance $(x,y,G)$, where
$G=\langle\pi_1,\ldots,\pi_r\rangle\leq S_m$,
we have $L=O(m+rm\log m)$. We let $P\geq2$
denote an upper bound on the order of every
composition factor of $G$. 
Since the string stabilizer problem is the
special case $y=x$, Theorem~\ref{thm:luks-reduction}
implies that an algorithm for computing string
transporters in time $\poly(L,P)$ yields an
algorithm for bounded-degree graph isomorphism
running in time $\poly(n,d!)$.

\subsection{A Classical Recursive Algorithm for String Transporters}
\label{sec:classical-recursion}

We now describe a recursive algorithm $\mathcal A$
that, given two strings $x,y\in\F_2^m$ and generators
for a permutation group $G\leq S_m$, computes the
transporter $\Iso_G(x,y)$. We denote an invocation
of this algorithm by $\mathcal A_G(x,y)$. Each
invocation returns either the empty set or a
representative of the transporter together with
generators for the stabilizer $G_x$. The main idea is to break the original problem into
smaller instances of the same problem, either over
\emph{proper subgroups of $G$} or on \emph{strings of shorter length}. The algorithm solves these instances recursively
and combines their solutions to recover the full
transporter. Since every recursive call either decreases
the string length or preserves the string length while
decreasing the group order, the recursion terminates.
 We distinguish between two cases, depending
on whether $G$ acts \emph{transitively} or \emph{intransitively} on
the $m$ string positions.

 \textbf{Intransitive case.}
Suppose the string positions admit a nontrivial partition
$[m]=D\sqcup\overline D$ such that \emph{every} permutation
$\pi\in G$ preserves both subsets setwise, i.e.,
$\pi(D)=D$. Such an action is called \emph{intransitive}. 
Since $G$ acts intransitively, it partitions $[m]$
into at least two orbits. Every permutation in $G$
preserves each orbit setwise. Thus, we can obtain
such a partition by choosing $D$ to be any orbit
of $G$ on $[m]$.
For reasons that will become clear in the quantum
algorithm, we choose $D$ to be a largest orbit of
$G$, which can be computed in polynomial time by
Theorem~\ref{thm:group-algorithms}$(ii)$. Let $G|_D=\{\pi|_D:\pi\in G\}$ denote the permutation
group induced by $G$ on $D$. Since $D$ contains fewer
than $m$ positions, we can invoke the same algorithm
recursively to compute
\[
    \mathcal A_{G|_D}(x|_D,y|_D)
    =\Iso_{G|_D}(x|_D,y|_D).
\]
If this transporter is empty, then clearly
$\Iso_G(x,y)=\varnothing$. Otherwise, the recursive
call returns a permutation $\sigma\in G|_D$ mapping
$x|_D$ to $y|_D$, together with generators for the
subgroup $K\leq G|_D$ that stabilizes $x|_D$.
Using this information, we wish to identify all
permutations in the original group $G$ that satisfy
the isomorphism constraint on $D$. Let $\pi_0\in G$
be any permutation whose restriction to $D$ is $\sigma$,
and let
\[
    H=\{\pi\in G:\pi|_D\in K\}
     =\{\pi\in G:(\pi x)|_D=x|_D\}.
\]
Thus, $H$ consists of all permutations in $G$ that
leave the string $x$ unchanged on $D$, but may act
nontrivially on its complement. Both $\pi_0$ and
generators for $H$ can be computed in polynomial
time using Theorem~\ref{thm:group-algorithms}$(iv)$ and Eq.~\eqref{eq:lift-coset}.
In particular, generators for $H$ are obtained by
lifting the generators of $K$ to $G$ and adjoining
generators for the pointwise stabilizer of $D$ in $G$.
Since $\pi_0$ maps $x$ to $y$ on $D$, every permutation
of the form $\pi_0h$, where $h\in H$, satisfies the
isomorphism constraint on $D$. Conversely, every
permutation in $G$ satisfying this constraint is of
this form. Thus,
\[
    \{\pi\in G:(\pi x)|_D=y|_D\}=\pi_0H.
\]
It remains to determine which permutations in the
coset $\pi_0H$ also satisfy the isomorphism constraint
on $\overline D$. Equivalently, we seek permutations
$h\in H$ that map $x$ to $\pi_0^{-1}y$ on
$\overline D$. 
We choose the largest orbit $D' \subseteq \overline{D}$ of $H$ on the remaining positions. Since $D'$ is an orbit of $H$, every $h \in H$ preserves $D'$ setwise. However, $\pi_0$ may not preserve $D'$. Thus, for a permutation $\pi_0 h$ to satisfy the isomorphism constraint on $D'$, we require 
$$
x_i = y_{\pi_0 h(i)} = (\pi_0^{-1} y)_{h(i)} \quad \text{for every } i \in D'.
$$
This gives the recursive call
\[
    \mathcal A_{H|_{D'}}
    \bigl(x|_{D'},(\pi_0^{-1}y)|_{D'}\bigr).
\]
If this transporter is empty, then
$\Iso_G(x,y)=\varnothing$. Otherwise, the recursive
call returns a permutation $v\in H|_{D'}$ and
generators for the subgroup $K'\leq H|_{D'}$
that stabilizes $x|_{D'}$. Let $h_0\in H$ be a
permutation whose restriction to $D'$ is $v$, and let
\[
    H'=\{h\in H:h|_{D'}\in K'\}.
\]
As before, generators for $H'$ can be computed by
lifting the generators of $K'$ to $H$ and adjoining
generators for the pointwise stabilizer of $D'$ in $H$.
The permutations satisfying the isomorphism constraints
on both $D$ and $D'$ are therefore precisely those
in the coset $\pi_0h_0H'$.

We repeat this procedure, maintaining the coset of
candidate permutations and choosing a largest orbit
of the current subgroup on the remaining positions
at each step. If at any step the recursive call
returns an empty transporter, we conclude that
$\Iso_G(x,y)=\varnothing$. Otherwise, upon processing
all positions, the remaining coset is precisely
$\Iso_G(x,y)$ and its associated subgroup is $G_x$.  
Importantly, the actions of $G$ on different orbits
may be correlated. By maintaining the full coset
of candidate permutations at each step, we ensure
that the isomorphism constraints on all processed
positions are satisfied simultaneously.

Let $m_i$ denote the number of positions in the
orbit processed at the $i$th step. Since we always
choose a largest remaining orbit and passing to a
subgroup can only split existing orbits into smaller
ones, we have $m_1\geq m_2\geq\cdots$.  Hence, each of the first
$i$ processed orbits contains at least $m_i$
positions. Moreover, these orbits are disjoint, and hence
$$
i m_i \leq \sum_{j=1}^i m_j \leq m.
$$
Thus, the $i$th recursive instance involves a
transitive permutation group acting on at most
$\lfloor m/i\rfloor$ positions. We will use this
bound when analyzing the running time of the
quantum algorithm. 

\textbf{Transitive case.}
Suppose $G$ acts transitively on $[m]$, i.e., for every
$i,j\in[m]$, there exists $\pi\in G$ such that
$\pi(i)=j$. In this case, there are no proper nonempty
invariant subsets, so we cannot directly restrict the
problem to a smaller subset of string positions.
Instead, we consider a \emph{block system}, a partition
\[
    [m]=B_1\sqcup\cdots\sqcup B_b,
    \qquad |B_i|=m/b,\quad b\geq2,
\]
such that every $\pi\in G$ permutes the blocks among
themselves.
We choose a maximal block system, i.e., one that admits no proper coarsening with at least two blocks. The induced action of $G$ on the blocks is then
primitive,\footnote{A transitive permutation group
is called \emph{primitive} if it admits no block
system other than the singleton partition and
the partition consisting of the entire domain.}
since any nontrivial block system for the induced
action would give a proper coarsening of the
original block system. Such a maximal
block system can be computed in polynomial time using the following lemma.
\begin{lemma}[Computing a maximal block system]\label{lem:maximal_block}
Given generators of a transitive group $G \leq S_m$ with $m \geq 2$, there exists a polynomial-time algorithm that outputs a maximal block system with $b \geq 2$ blocks and the induced action on the blocks is primitive.
\end{lemma}
\begin{proof}
We use the following protocol. We start with the singleton partition. For each pair of current blocks, we try merging them in a copy of the partition using Atkinson's method~\cite{atkinson75,seress2003permutation}. Whenever two points in the same part have images under a generator in different parts, we merge those parts. Every such merge is forced by invariance. Once no further merge is forced, the generators permute the parts, so this is the
finest invariant coarsening joining the chosen pair. If at least two parts remain, we adopt the coarsening and restart. Otherwise we try the next pair. If all pairs fail, the partition is maximal. Indeed, any proper invariant coarsening with at least two parts would allow us to merge at least one pair. The induced action is primitive, since a nontrivial invariant partition of the blocks would give precisely such a coarsening. 
There are at most $m-2$ successful rounds and at most $\binom m2$ trials per
round. Each trial uses at most $m-1$ merges, each found by scanning the
generators and pairs of points.
\end{proof}
Let us now consider
\[
    N=\{\pi\in G:\pi(B_i)=B_i
    \text{ for all }i\in[b]\}
\]
be the subgroup of permutations that \emph{preserve each
block} (from Lemma~\ref{lem:maximal_block}) individually. Unlike $G$, which can permute
the blocks among themselves, $N$ only permits
permutations within the blocks. Since conjugating
any such permutation by an element of $G$ merely
relabels the blocks, $N$ is a normal subgroup of $G$. Theorem~\ref{thm:group-algorithms}$(iv)$ can be used to obtain the generators of $N$.
The quotient group $G/N$ describes the permutation
action on the blocks themselves and, by our choice
of block system, acts primitively on $b$ positions. When $G$ itself is primitive, the algorithm returns the singleton partition, so we have $b=m$ and $N=\{\id\}$.

The advantage of passing from $G$ to $N$ is that
every block is now an \emph{invariant subset}.
Using the same coset-maintenance argument as above,
we impose the isomorphism constraints on
$B_1,\ldots,B_b$ successively while maintaining
the full coset of candidate permutations.
 After processing each block,
we retain precisely those permutations satisfying
the constraints on all blocks processed so far.
Since every subgroup of $N$ preserves each block
individually, imposing the constraint on a new block
requires a single recursive transporter computation
on a domain of size $m/b$. Thus, each invocation of
the transporter algorithm over $N$ can be implemented
using at most $b$ recursive transporter computations
on domains of size $m/b$, together with polynomial
additional computation. The main challenge is to
efficiently reduce transporter computations over $G$
to transporter computations over~$N$.

Note that every group arising in the recursion
is obtained from $G$ by passing to subgroups or
restricting their permutation actions.  Consequently, the upper bound
$P$ on the orders of the composition factors is
preserved throughout the recursion. Similarly, if
every composition factor of $G$ is isomorphic to
a subgroup of $S_d$, then the same holds for every
group arising in the recursion. Moreover, using
standard permutation-group algorithms, we maintain
generating sets of polynomial size in the permutation
degree throughout the recursion. 
In the transitive case, given a block system
consisting of $b$ blocks, the recursion proceeds~as
\[
    \underbrace{\Iso_G(x,y)}_{\text{length }m}
    \quad\longrightarrow\quad
    \underbrace{\Iso_N(\widetilde x,\widetilde y)}
               _{\text{length }m}
    \quad\longrightarrow\quad
    \underbrace{\text{Transporters on individual blocks}}
               _{\text{length }m/b},
\]
where the first reduction may produce multiple
instances over $N$, with different strings
$\widetilde x,\widetilde y$. While the second
reduction decreases the string length by a factor
of $b$, the first reduction leaves the string
length unchanged and may require many recursive
calls to the transporter algorithm over $N$.
Since each of these calls may itself involve
further recursive computations, this multiplicative
overhead can become prohibitively large.

\subsection{The Bottleneck in the Classical Recursion}
\label{sec:classical-bottleneck}

We now describe the main recursive step (and its cost) that our
quantum algorithm will improve. Suppose we are given
two strings $x,y\in\F_2^m$, a permutation group
$G\leq S_m$, and a normal subgroup
$K\trianglelefteq G$, where both $G$ and $K$ are
specified by generators. We assume access to an
algorithm $\mathcal A_K$ that, on input any two
strings $u,v\in\F_2^m$, computes the full transporter
\[
    \mathcal A_K(u,v)
    =\Iso_K(u,v)
    =\{\pi\in K:\pi u=v\}.
\]
Our goal is to construct an algorithm $\mathcal A_G$
that computes $\Iso_G(x,y)$. 
Recall that computing a transporter means returning
either the empty set or a coset representation
consisting of one isomorphism and generators for
the stabilizer of the source string. Let $q=|G/K|=|G|/|K|$ denote the order of the
quotient group. The classical reduction exploits
the partition of $G$ into $q$ disjoint cosets
\[
    G=K\pi_1\sqcup\cdots\sqcup K\pi_q,
\]
where $\pi_1,\ldots,\pi_q\in G$ are coset
representatives with $\pi_1 = \id$. Since every permutation in $G$
can be written as $\sigma\pi_i$ for some
$\sigma\in K$ and $i\in[q]$, we have

\begin{equation}
\label{eq:classical-quotient}
    \Iso_G(x,y)
    =
    \bigsqcup\nolimits_{i=1}^q\Iso_K(\pi_i x,y)\pi_i.
\end{equation}
Each nonempty transporter $\Iso_K(\pi_i x,y)$
has the form $\sigma_i K_{\pi_i x}$. By normality
of $K$, we have
$K_{\pi_i x}=\pi_i K_x\pi_i^{-1}$.
Thus, setting $t_i=\sigma_i\pi_i$, we obtain
\[
    \Iso_G(x,y)=\bigsqcup_{i:\,t_i\text{ exists}}t_iK_x.
\]
If every transporter is empty, return $\emptyset$.
Otherwise, choose any representative $t_0$ from
the nonempty transporters. Since
$\Iso_G(x,y)=t_0G_x$, we recover
$    G_x=\langle K_x,\{t_0^{-1}t_i\}_i\rangle.$ 
Consequently, computing the full transporter
requires only $q$ invocations of $\mathcal A_K$
and $\poly(L,q)$ additional computation.

\begin{lemma}
\label{lem:classical-quotient}
Let $K\trianglelefteq G\leq S_m$ be permutation
groups specified by generators, and let $q=|G/K|$.
Given access to an algorithm $\mathcal A_K$ for
computing string transporters over $K$, one can
compute $\Iso_G(x,y)$ using $O(q)$ calls to
$\mathcal A_K$ and $\poly(L,q)$ additional
classical computation.
\end{lemma}
We now return to the transitive case, where our goal
is to reduce transporter computations over $G$ to
transporter computations over the subgroup $N$ that
preserves each block individually. Applying
Lemma~\ref{lem:classical-quotient} directly with $K=N$
requires $O(|G/N|)$ calls to $\mathcal A_N$,
together with $\poly(L,|G/N|)$ additional computation.
Each call of $\mathcal A_N$ subsequently reduces
to at most $b$ transporter computations on strings
of length $m/b$. Denoting $T (m,P)$
for the classical running time, the transitive case
gives the recurrence
\[
   T(m,P)
    \leq O(|G/N|)\cdot b\cdot T(m/b,P)
    +\poly(L,|G/N|).
\]
The difficulty is that the order of the quotient
$G/N$ can be large, even when its composition
factors have small order. 
Since $G/N$ acts primitively on the $b$ blocks
and every composition factor of $G/N$ is isomorphic
to a subgroup of $S_d$, a theorem of Babai, Cameron
and P\'alfy~\cite{BCP82} gives
$    |G/N|\leq b^{O(d)}.$
 Substituting this bound into the above recurrence
gives
\[
   T(m,d)
    \leq b^{O(d)}T (m/b,d)
    +\poly(L,b^{O(d)}).
\]
In the intransitive case, the recursive instances
have disjoint domains whose total size is at most
$m$. Combining the two cases, a straightforward
induction gives a running time of $\poly(L)m^{O(d)}$. 
Recall that the string stabilizer problem is a special
case of the string transporter problem, obtained by
setting $y=x$. By Theorem~\ref{thm:luks-reduction},
bounded-degree graph isomorphism reduces to $n^{O(1)}$
such computations with $L,m=n^{O(1)}$. Thus, the
classical algorithm described above solves graph
isomorphism on graphs of maximum degree $d$ in
time $n^{O(d)}$.

\section{A Quantum Algorithm for Graph Isomorphism}
\label{sec:quantum}
Recall that the computational bottleneck in the recursion
for string transporters is the reduction from a permutation
group to a normal subgroup, which requires many recursive
transporter computations without decreasing the string
length. It is useful to distinguish two separate costs
incurred by the reduction of
Lemma~\ref{lem:classical-quotient}:
\begin{enumerate}
    \item The number of recursive invocations of
    $\mathcal A_K$.
    \item The additional local computation, which
    is polynomial in $L$ and $q$.
\end{enumerate}
Our quantum reduction improves the first of these,
reducing the number of invocations from $O(q)$ to
$O(\log q)$ ideal coherent calls for constant error.
However, this alone does not suffice. Applied directly
with $K=N$, the local computation is $\poly(L,|G/N|)$,
which can itself be superpolynomial in $m$. Obtaining
a running time of $\poly(L,P)$ therefore requires
controlling both costs simultaneously: we must pass
from $G$ to $N$ through quotients whose orders are
bounded by $P$, while controlling the cumulative
number of recursive calls.

\textbf{Relation to HSP.}
Our approach is related to the translating coset problem
introduced by Friedl et al.~\cite{fimss}, which generalizes
both the hidden subgroup and hidden translation problems.
Their approach uses uniform superpositions over group
orbits to reduce a translating coset instance over $G$
to instances over a normal subgroup $K$ and the quotient
$G/K$. However, their recursive reductions exploit
structural properties of solvable groups and Abelian
quotients, whereas the quotients arising in Luks's
algorithm may be nonabelian simple groups. Moreover, our computational requirements are different:
we can afford $\poly(L,q)$ gates to process the quotient,
but only $\polylog(q)$ recursive invocations of
$\mathcal A_K$. The results of~\cite{fimss} do not
directly provide such a reduction for arbitrary quotient
groups. Instead, we reformulate the $q$ recursive
transporter instances as quantum state comparison
problems. The key idea is to construct a small collection
of quantum orbit states and reuse them across all
$q$ comparisons, as we describe next.

\subsection{Preparing Quantum Orbit States}
\label{sec:orbit-states}

Recall that we are given two strings $x,y\in\F_2^m$,
a permutation group $G\leq S_m$, and a normal subgroup
$K\trianglelefteq G$, where both groups are specified
by generators. Let $q=|G/K|$. For a string $x\in\F_2^m$,
let $Kx=\{\sigma x:\sigma\in K\}$ denote its orbit under
$K$. We define the corresponding $m$-qubit \emph{orbit
state} as the uniform superposition
\[
    \ket{Kx}=\frac{1}{\sqrt{|Kx|}}
    \sum_{z\in Kx}\ket z.
\]
Since two orbits under the same group are either identical
or disjoint, we have  $ \langle Kx|Ky\rangle=1$ if and only if $\Iso_K(x,y)\neq\varnothing.$ 
Thus, deciding whether two strings are isomorphic under
$K$ is equivalent to distinguishing two \emph{identical} quantum
states from two \emph{orthogonal} quantum states. 

Our first objective is to prepare the orbit state
$\ket{Kx}$ using only a constant number of ideal
coherent invocations of $\mathcal A_K$. By an \emph{ideal coherent invocation} of $\A_K$, we mean that we have access to a unitary $U_K$ that implements the following transformation
\begin{equation}\label{eq:def_U_K}
U_K\ket{u}\ket{v}\ket{t}
   =\ket{u}\ket{v}\ket{t\oplus\operatorname{enc}(\Iso_K(u,v))},   
\end{equation}
where $\oplus$ denotes bitwise addition modulo two and $\operatorname{enc}(\Iso_K(u,v))$ is the canonical representation of the transporter. For $t=0$, the last register contains the canonical representation of the transporter as in
Lemma~\ref{lem:canonical}. Since adding the same bit string twice leaves $t$ unchanged, $U_K^\dagger=U_K$. Thus, application of $U_K^\dagger$ on the inputs $u,v$ uncomputes this register. In the process, we also prepare $\ket{K_x}$, the uniform superposition over the elements of the stabilizer $K_x$. We have the following guarantee regarding preparation of orbit states.

\begin{lemma}
\label{lem:orbit-preparation}
Let $K\leq S_m$ be specified by generators and 
$x\in\F_2^m$. Given ideal coherent access to
$\mathcal A_K$ and its inverse, we can prepare
$\ket{K_x}\otimes\ket{Kx}$ upto error
$\varepsilon$ using $O(1)$ oracle invocations and
$\poly(L,\log(1/\varepsilon))$~additional gates.
\end{lemma}
\begin{proof}
We begin by preparing a uniform superposition over
all permutations in $K$. By
Theorem~\ref{fact:chain}, every permutation
$\sigma\in K$ can be uniquely represented as a product
of transversal elements. Let $T_1,\ldots,T_m$ be the transversals of Theorem~\ref{thm:group-algorithms}. We prepare a uniform superposition over each $T_i$ and reversibly compute the product of the chosen permutations. The resulting state is then
\[
  \frac{1}{\sqrt{|K|}}\sum_{\tau_1\in T_1,\ldots,\tau_m\in T_m}
   \ket{\tau_1,\ldots,\tau_m}\ket{\tau_1\cdots\tau_m}.
\]
Sifting (or the algorithm of Theorem~\ref{thm:group-algorithms}) recovers the tuple from the product. So we can uncompute the first register by reversibly computing the tuple from the product and adding it bitwise into the first register. Note that every $\sigma\in K$ occurs exactly once. We then introduce a second register containing $x$
and coherently apply the permutation $\sigma$ in the first
register to the second register, obtaining
\[
  \frac{1}{\sqrt{|K|}}\sum_{\sigma\in K}\ket{\sigma}\ket{\sigma x}
  =\frac{1}{\sqrt{|K|}}\sum_{z\in Kx}
      \left(\sum_{\sigma\in\Iso_K(x,z)}\ket{\sigma}\right)\ket z .
\]
We have so far not made any call to $\mathcal A_K$. Each $T_i$ has at most $m$ elements. All the permutation-group computations can be implemented reversibly in polynomial time.
Preparing the uniform superpositions over the
transversal elements to sufficient precision gives
the above state to vector-norm error at most
$\varepsilon$ using $\poly(L,\log(1/\varepsilon))$
gates.

However, the two registers are generally entangled, so
discarding the first register does not produce the desired
orbit state. To disentangle them, we exploit the fact
that $\mathcal A_K$ \emph{computes the full transporter
$\Iso_K(x,z)$}. Given its coset representation, we can
compute its lexicographically smallest representative
$\tau_z$, satisfying $\tau_zx=z$, in polynomial time,
as described in Lemma~\ref{lem:least-coset}.
Importantly, $\tau_z$ depends only on $x,z$ and $K$,
and not on the particular permutation $\sigma$ that
produced $z=\sigma x$. 
To compute $\tau_z$ in superposition, we invoke
$\mathcal A_K$ coherently using $U_K$ (Eq.~\eqref{eq:def_U_K}). We obtain
\[
    \ket{x}\ket{z}\ket{0}
    \longmapsto
    \ket{x}\ket{z}\ket{\operatorname{enc}(\Iso_K(x,z))},
\]
where the last register contains the canonical
representation of the transporter. From this
representation, we can reversibly compute $\tau_z$.
We discuss how to implement such coherent invocations
of a bounded-error algorithm in Section~\ref{sec:recover-transporter}.
 Since
$\tau_z^{-1}\sigma\in K_x$ whenever $\sigma x=z$,
we perform the reversible transformation
\[
    \ket{\sigma}\ket z\ket{\tau_z}
    \longmapsto
    \ket{\tau_z^{-1}\sigma}\ket z\ket{\tau_z}.
\]
For each $z\in Kx$, this maps $\Iso_K(x,z)=\tau_zK_x$ bijectively onto $K_x$. We uncompute $\tau_z$. Since $x$ and $z$ are unchanged, we apply $U_K^\dagger$ to uncompute the transporter. This gives
\[
    \frac{1}{\sqrt{|K|}}
    \sum_{z\in Kx}\sum_{\alpha\in K_x}
    \ket{\alpha}\ket z
    =
    \ket{K_x}\otimes\ket{Kx},
\]
where we have used $|K|=|K_x||Kx|$. The two registers are now
completely disentangled, and the second register
contains the desired orbit state. Since the remaining operations are unitary, the
initial preparation error of $\varepsilon$ is
preserved throughout the construction. This completes the proof.
\end{proof}

\subsection{Reusing Orbit States Across Quotient Elements}
\label{sec:orbit-reuse}
Recall from the classical reduction in
Section~\ref{sec:classical-bottleneck} that we need
to determine, for each coset $K\pi_i$, whether
$\Iso_K(\pi_i x,y)$ is nonempty. The classical
algorithm solves each of these $q$ instances
separately by invoking $\mathcal A_K$.
Our objective is to obtain the same information
without making $q$ recursive invocations. 
Having prepared the orbit states $\ket{Kx}$ and
$\ket{Ky}$, we could determine whether $\pi_i x$
and $y$ are isomorphic under $K$ by comparing
$\ket{K(\pi_i x)}$ and $\ket{Ky}$. At first glance,
this appears to require preparing a different
orbit state for each $\pi_i$. However, the \emph{normality
of $K$} allows us to obtain all these orbit states
from $\ket{Kx}$ without further invocations of
$\mathcal A_K$. Indeed, since $\pi_iK\pi_i^{-1}=K$,
we have
\[
    \pi_i\ket{Kx}
    =\frac{1}{\sqrt{|Kx|}}\sum_{z\in Kx}\ket{\pi_i z}
    =\ket{K(\pi_i x)}.
\]
Thus, applying $\pi_i$ to the orbit state of $x$
is equivalent to preparing the orbit state of
$\pi_i x$. The former operation simply involves
permuting the qubits and requires no recursive
computation. Here, applying $\pi_i$ to an $m$-qubit state simply
means permuting its qubits according to $\pi_i$.
Consequently,
\[
    \Iso_K(\pi_i x,y)\neq\varnothing
    \quad\Longleftrightarrow\quad
    \pi_i\ket{Kx}=\ket{Ky}.
\]
Otherwise, the corresponding orbit states are orthogonal.
A natural way to compare these states is to use the
$\textsf{SWAP}$ test, which accepts two pure states $\ket\psi$
and $\ket\phi$ with probability
$(1+|\langle\psi|\phi\rangle|^2)/2$. In our setting,
the acceptance probability is either $1$ or $1/2$. 

However, performing and measuring these tests may
disturb the orbit states. Since there are $q$ cosets to examine, preparing
fresh orbit states for each comparison would require
$O(q)$ invocations of $\mathcal A_K$, thereby
recovering the same recursive overhead as in the
classical algorithm. Our main quantum insight is that we can
perform all $q$ comparisons while \emph{reusing a small
collection} of orbit states. 
Suppose we are given $a$ copies of each of two states
$\ket\psi$ and $\ket\phi$, promised to be either identical
or orthogonal. 
Given $a$ copies each of $\ket\psi$ and $\ket\phi$,
we perform $a$ swap tests coherently and accept if
and only if all tests accept. The acceptance probability
is $1$ if the states are identical and $2^{-a}$ if
they are orthogonal. Rather than measuring the acceptance bit, we copy
it into an output register and reverse the computation.
This restores the original states exactly in the
identical case. In the orthogonal case, the resulting
state differs from the ideal state, in which the
original states are restored and the output bit is
zero, by at most $\sqrt{2}\,2^{-a/2}$ in vector norm,
since the incorrect acceptance component has squared
norm $2^{-a}$.

We now prepare $a$ copies of each of the orbit states
$\ket{Kx}$ and $\ket{Ky}$. For each coset representative
$\pi_i$, we perform the following operations: $(i)$ Apply $\pi_i$ to the copies of $\ket{Kx}$; $(ii)$ Coherently compare these states with the copies
    of $\ket{Ky}$, copy the decision bit to an output
    register, and reverse the comparison circuit; $(iii)$ Apply $\pi_i^{-1}$ to approximately restore
    the original orbit states. By a triangle inequality, comparing each invocation with
its ideal action on the undisturbed orbit states, the
total error accumulated over the $q$ comparisons is
at most $O(q2^{-a/2})$. Choosing
$a=O(\log q/\varepsilon)$
makes this error at most $\varepsilon/2$. Preparing each
of the $2a$ orbit states to precision $\varepsilon/(4a)$
contributes at most another $\varepsilon/2$, by unitary
invariance and the triangle inequality. Thus, the
total vector-norm error is at most $\varepsilon$, and
all comparison outcomes are correct simultaneously
with probability at least $1-\varepsilon$. Consequently, by Lemma~\ref{lem:orbit-preparation},
we require only $O(\log (q/\varepsilon))$ ideal
coherent invocations of $\mathcal A_K$ and its inverse.
All subsequent comparisons require no further invocations
of $\mathcal A_K$. 

\subsection{Recovering the Full Transporter}
\label{sec:recover-transporter}
The above procedure identifies all cosets containing
an isomorphism from $x$ to $y$. If none exists, return
the empty transporter. Otherwise, choose the successful
coset $K\pi_i$ of smallest index and invoke
$\mathcal A_K(\pi_i x,y)$ to obtain an isomorphism
$\sigma\in K$ and generators for $K_{\pi_i x}$.
Setting $\pi_0=\sigma\pi_i$, we have $\pi_0x=y$ and,
by normality of $K$,
$K_x=\pi_i^{-1}K_{\pi_i x}\pi_i$. Since $\Iso_G(x,y)=\pi_0G_x$, multiplying the successful
quotient cosets by $K\pi_0^{-1}$ gives the subgroup
$\overline{G_x}$ of $G/K$. Using the greedy procedure
of Section~\ref{sec:classical-bottleneck}, compute
generators $K\pi_0^{-1}\pi_{i_1},\ldots,
K\pi_0^{-1}\pi_{i_t}$ for $\overline{G_x}$,
where $t\leq\lfloor\log q\rfloor$.
For each $j\in[t]$, invoke
$\mathcal A_K(\pi_{i_j}x,y)$ to obtain $\sigma_j\in K$
satisfying $\sigma_j\pi_{i_j}x=y$.
Setting $g_j=\pi_0^{-1}\sigma_j\pi_{i_j}$ gives
\[
    G_x=\langle K_x,g_1,\ldots,g_t\rangle,
    \qquad \Iso_G(x,y)=\pi_0G_x.
\]
Thus, recovering the full transporter requires at
most $\lfloor\log q\rfloor+1$ additional invocations
of $\mathcal A_K$. We check that the identified
stabilizer cosets form a subgroup of $G/K$ and that
the returned representative and stabilizer generators
satisfy their respective constraints, reporting
failure otherwise. We then compute the canonical
representation using Lemma~\ref{lem:canonical}.
The additional computation takes $\poly(L,q)$ time.
Combining this with the orbit-state comparison
procedure gives the following quantum analogue of
Lemma~\ref{lem:classical-quotient}.

\begin{lemma}
\label{lem:quantum-quotient}
Let $K\trianglelefteq G\leq S_m$ be permutation groups
specified by generators, let $x,y\in\F_2^m$, and let
$q=|G/K|\geq2$. Let $L$ denote the 
input length. Given ideal coherent access to
$\mathcal A_K$ and its inverse, there is a quantum
algorithm that computes the canonical representation
of $\Iso_G(x,y)$ with probability
$\geq 1-\varepsilon$, using
$O(\log q+\log(1/\varepsilon))$ invocations of
$\mathcal A_K$ and its inverse and
$\poly(L,q,\log(1/\varepsilon))$ additional gates.
\end{lemma}

Thus, the quantum algorithm still examines all $q$
cosets, but reuses the quantum information obtained
from the recursive computations. To implement recursive
invocations coherently, we use standard amplification
followed by copying the canonical output and uncomputing.
This achieves error $\delta$ using $O(\log(1/\delta))$
forward or inverse executions. For quantum-valued inputs,
retaining an untouched reference copy of each input
ensures the same error guarantee on superpositions
of valid inputs.
By a hybrid argument, amplifying each of the $r$
immediate recursive invocations to error $1/(100r)$
suffices to maintain constant success probability,
with $O(\log r)$ overhead per invocation. Importantly,
this overhead depends only on the immediate recursive
invocations, not the entire recursion tree.
Applying this to Lemma~\ref{lem:quantum-quotient}
gives a $9/10$-correct algorithm over $G$ from a
$9/10$-correct algorithm over $K$, using
$(\log q)^{O(1)}$ recursive executions and
$\poly(L,q)$ additional gates.

\subsection{A quantum FPT algorithm with exponential degree dependence} 
We now comment on the time complexity of string isomorphism. To this end, we will need the following structure result concerning the composition factors of primitive permutation groups. For a simple group $S$, we denote by $\mu(S)$ its minimum faithful permutation degree i.e., the smallest integer $r$ such that $S$ embeds into $S_r$. 
\begin{theorem}[{\cite[Theorem~1.8]{emst}}]
\label{thm:composition-degree}
Let $G\leq S_b$ be a primitive permutation group of degree $b\geq2$, with composition factors
$S_1,\ldots,S_e$, counted with multiplicity. Then
$    \prod_{i=1}^e\mu(S_i)<b^5.$
\end{theorem}

Our main result is then the following.
\begin{theorem}\label{thm:cap-transport}
Let $G\le S_m$ be a group of $\compcap P$ specified by generators. Given $P$ and two strings $x,y\in\F_2^m$, there is a quantum algorithm that computes the canonical representation of $\Iso_G(x,y)$ in time $\poly(L,P)$
with probability at least $9/10$.
\end{theorem}
\begin{proof}
In the transitive case with $m>1$, we compute a maximal block system using Lemma~\ref{lem:maximal_block}. We lift a composition series of the primitive group $G/N$ on its $b$ blocks to obtain
\[
G=H_0\rhd H_1\rhd\cdots\rhd H_e=N,\qquad
S_i=H_{i-1}/H_i,\qquad q_i=|S_i|\le P.
\]
We then apply Section~\ref{sec:recover-transporter} successively for $i=e,\ldots,1$. Enumerating each quotient costs $\poly(L,P)$ locally. To bound the product of
the recursive costs, let $\mu_i$ be the minimum faithful permutation degree of
$S_i$. By Theorem~\ref{thm:composition-degree},
$\prod_i\mu_i\le b^5$, counting multiplicities. Since $q_i\le\mu_i!$ and $\mu_i\ge2$,
the positive integer $w_i=\lceil\log(1+\log q_i)\rceil$ satisfies
$w_i\le 4\log\mu_i$.~Hence
\[
 \sum_iw_i\le20\log b,\qquad
 \prod_i(1+\log q_i)^{O(1)}\le 2^{O(\sum_iw_i)}=b^{O(1)}.
\]

To obtain a fixed circuit on inputs of size at most $s$, group the possible block counts by $2^k\le b<2^{k+1}$. For each $k$, schedule a controlled branch for every sequence of positive weights with sum at most $20(k+1)$. There are at most $2^{20(k+1)}$ such sequences, by counting compositions of integers. Only the branch selected by the input and its deterministically computed chain is
active. At weight $w_i$ reserve $r_i=C_0 2^{w_i}$ oracle calls for a sufficiently
large absolute integer $C_0$, since $1+\log q_i\le 2^{w_i}$. With error
$1/(100r_i)$ per call, this costs $O(r_i\log r_i)=2^{O(w_i)}$ executions of
the next level. At each return, use Lemma~\ref{lem:canonical} to encode the
answer. Pad quotient tables to $P^2$ entries and disable unused operations. At the bottom, reserve $2^{k+1}$ block calls on at most $\floor{s/2^k}$ positions,
each with error $1/(100\cdot 2^{k+1})$. The extra $O(k)$ repetitions per call
still leave at most $2^{O(k)}$ executions on shorter strings, counting all
branches. In the intransitive case give the $i$th orbit call error
$1/(100(i+1)^2)$. This costs $O(\log i)$ executions on a transitive instance
of size at most $\floor{s/i}$. Both error sums are at most $1/100$. With ideal
answers both updates are exact, so the success probability remains at least
$9/10$ at each level.

Retain the inputs and branch choices, combine the controls into one enable bit
per call and uncompute it on return. Bound all loops even on erroneous branches,
reporting failure on overflow. Every pair of strings is valid for the fixed lower
group in a quotient step. In orbit and block updates only histories with ideal
answers enter the hybrid estimate. Reversible computations and rotations can be
compiled uniformly, including gate synthesis in the preparation error of
Lemma~\ref{lem:orbit-preparation}.

Let $U(s),V(s)$ bound the gate counts for general and transitive inputs
on at most $s$ positions. A general call on a transitive input can make one
transitive call at the same size. Generator reduction keeps all recursive
descriptions polynomial in $L$. Since $s\le m\le L$, summing the local work over
the scheduled branches and all prefixes of the weight sequences costs at most
$F=\poly(L,P)$. For absolute constants $c,C$ we obtain
\[
\begin{aligned}
 V(s)&\le F+\sum_{k=1}^{\lfloor\log s\rfloor}2^{c(k+1)} U(\floor{s/2^k}),\quad 
 U(s)\le F+C\sum_{i=1}^{s}\log(2i)\,V(\floor{s/i}).
\end{aligned}
\]
We claim that $V(s)\leq 2Fs^p$ and $U(s)\leq AFs^p$
for some constants $A$ and $p$.
Indeed, choose
$A\geq 1+2C\sum_{i\geq1}\log(2i)/i^2$
and then choose $p\geq2$  such that
$A\sum_{k\geq1}2^{c(k+1)-pk}\leq1$.
The bounds follow by induction on $s$, first
establishing the bound on $V(s)$ and then using it
to bound $U(s)$. The same induction establishes
correctness.
\end{proof}

For $n$-vertex graphs of maximum degree at most $d\ge2$, the reduction
of Theorem~\ref{thm:luks-reduction} makes at most $R=n^{O(1)}$ adaptive string stabilizer
calls with $L=n^{O(1)}$. Each composition factor of the queried group $G$ embeds in $S_d$, so $G$ has cap $d!$. Taking $y=x$ and $P=d!$ in Theorem~\ref{thm:cap-transport} gives generators for $\Iso_G(x,x)=G_x$. By majority vote on canonical outputs, each call has error at most $1/(3R)$
given correct earlier answers. A union bound gives a quantum algorithm for graph isomorphism with running time $\poly(n,d!)$ and error at most $1/3$.

\section{Improved Degree Dependence}
\label{sec:improveddegree}
The quantum algorithm of Section~\ref{sec:quantum}
achieves fixed-parameter tractability by reducing the
number of recursive invocations in Luks's algorithm
from $q$ to $\polylog q$, where $q$ is the order of
the quotient group. However, the additional computation
remains polynomial in $q$, since we perform a $\SWAP$
test for each coset representative. In particular,
processing an alternating composition factor $A_d$
incurs a cost of $d!/2=2^{\Theta(d\log d)}$. 
To improve the dependence on $d$, we develop a
different recursive strategy that exploits both the
structure of primitive permutation groups and our
quantum reduction. The key idea is to reduce string
isomorphism on $m$ positions to polynomially many
instances on at most $\lceil m^{3/4}\rceil$ positions,
while incurring only quasipolynomial overhead in $d$.
This leads to the following improved running time.

\begin{theorem}\label{thm:improved_iso}
Let $G\leq S_m$ be specified by generators, with
$G\in\Gamma_d$. There is a quantum algorithm that,
with probability at least $9/10$, solves each of
the following problems:
\begin{enumerate}
    \item Given $x,y\in\Sigma^m$, compute $\Iso_G(x,y)$.
    \item Given $J\leq G\times G$ and $z\in G$, compute the
\emph{paired transporter} $\{(u,v)\in J:uv^{-1}=z\}$.
\end{enumerate}
The running time in both cases is $\poly(L,d^{\log d})$,
where $L$ denotes the explicit input length.
\end{theorem}
We solve both problems by simultaneous induction
on the permutation degree. For instances of size
$m\leq d^C$ for constant $C>1$ we use the classical algorithm
of~\cite[Proposition~7.2]{hjr}. The paired transporter
problem can be expressed as a string transporter
problem on $[m]^2$ by comparing the graphs of the
identity permutation and $z$, under the action
$(u,v)(i,j)=(v(i),u(j))$. Thus, both problems can
be solved in the base case in time
$\poly(L,d^{\log d})$. It remains to describe the recursive algorithm for
larger instances $m>d^C$. As in Luks's algorithm, the
intransitive case is handled by successively imposing
the isomorphism constraints on individual orbits,
maintaining a coset of candidate permutations.
We therefore focus on the transitive case.
Rather than computing the entire transporter at once,
we seek to progressively restrict the set of candidate
permutations until every remaining permutation is an
isomorphism. To formalize this approach, we introduce
the following subroutine.

\begin{definition}
Given two strings $x,y$ and generators of a permutation
group $G$ acting on their positions, we define
$\NewRes(G,x,y)$ to be a subroutine that returns
one of the following:
\begin{enumerate}
    \item $\emptyset$, if $\Iso_G(x,y)=\emptyset$;
    \item $G$, if $\Iso_G(x,y)=G$;
    \item a coset $aH$, where $H<G$ and $a\in G$,
    such that $\Iso_G(x,y)\subseteq aH$.
\end{enumerate}
\end{definition}
Notice that these cases cover all possibilities,
since the transporter is either empty or a coset of 
a subgroup of $G$. Importantly, $\NewRes$ need not 
compute the entire transporter in a single invocation;
it suffices to identify a smaller coset containing all
possible isomorphisms. By repeatedly invoking the oracle
on the restricted instances, we can progressively
narrow down the set of candidate permutations until
we recover the full transporter. The following lemma 
shows that only logarithmically many such invocations suffice.
\begin{lemma}
The transporter $\Iso_G(x,y)$ can be computed using
$O(\log|G|)$ invocations of $\NewRes$ and polynomial
additional computation.
\end{lemma}
\begin{proof}
We maintain a coset $tH$ of candidate permutations,
initially setting $t=\id$ and $H=G$. Invoke $\NewRes$
on $\Iso_H(x,t^{-1}y)$. If the oracle returns $\emptyset$,
return $\emptyset$; if it returns $H$, return~$tH$.
Otherwise, suppose it returns a coset $aK$, where $K<H$.
We update
$t\leftarrow ta$, $H\leftarrow K$
and invoke the oracle on the resulting instance.
Since $K$ is a proper subgroup of $H$, each nonterminal
invocation reduces the order of the current group by
 a factor of two. Thus,
$O(\log|G|)$ invocations~suffice.
\end{proof}
The above lemma reduces the problem of computing
string transporters to implementing $\NewRes$
efficiently. Since $G\leq S_m$, only polynomially
many invocations of $\NewRes$ are required.
Our goal is to implement each invocation using
polynomially many recursive computations on
substantially smaller permutation domains,
without incurring the cost of enumerating large
alternating groups. The following lemma, whose
proof occupies the remainder of this section,
establishes precisely this reduction.

\begin{lemma}\label{lem:newres-degree}
Let $G\in\Gamma_d$ act transitively on $m$ positions for $m>d^C$. The subroutine $\NewRes$ can be
implemented using $m^{O(1)}$ recursive transporter
computations on domains of size at most
$\lceil m^{3/4}\rceil$ and $\poly(m,d^{\log d})$ gates. These bounds also hold for
subsequent restrictions of $G$.
\end{lemma}
The proof of Lemma~\ref{lem:newres-degree} proceeds
as follows.
\begin{enumerate}
    \item \textbf{Structure of primitive groups
    (Section~\ref{sec:primitive}).}
    We establish a structural dichotomy for primitive
    permutation groups: either we can exploit the
    structure of their composition factors to process
    them efficiently using quantum techniques, or we
    can exploit the structure of their permutation
    actions to represent the same groups on smaller
    domains. Both approaches allow us to avoid
    enumerating large alternating groups.

    \item \textbf{Implementing $\NewRes$
    (Section~\ref{sec:implementnewres}).}
    Using the above dichotomy, we choose a block system,
    i.e., a partition of the string positions into blocks
    that are permuted among themselves by $G$, which
    allows us to efficiently compute transporters
    between individual blocks. However, the permutation
    actions on different blocks need not be independent,
    and hence these local transporters must be combined
    to obtain a single permutation satisfying the
    isomorphism constraints on all blocks simultaneously.
    We address this by successively passing
    to quotients by carefully chosen normal subgroups,
    which are either elementary Abelian or direct
    products of nonabelian simple groups. The resulting
    algorithm relies on the following~subroutines.

    \item \textbf{List isomorphism
    (Section~\ref{sec:listiso}).}
    Unlike ordinary string isomorphism, where
    permutations merely rearrange symbols, the
    comparisons between blocks involve substrings
    whose contents can themselves be permuted.
    This motivates a generalization of string
    isomorphism to lists of objects, where a permutation
    can both rearrange the entries of a list and act
    on the individual objects. We reduce this problem
    to ordinary string isomorphism and coset intersections.

    \item \textbf{Abelian consistency
    (Section~\ref{sec:abelian}).}
    Passing to a quotient $G/N$ relaxes the original
    isomorphism constraints by allowing each block
    to be corrected independently using a different
    element of $N$. An isomorphism of the entire string,
    however, requires a single element of $N$ that
    works on all blocks simultaneously. When $N$ is
    elementary Abelian, the possible corrections on
    each block form an affine subspace, and finding
    a common correction amounts to determining whether
    these subspaces have a nonempty intersection.
    We exploit this linear-algebraic structure to
    impose the consistency constraints efficiently.

    \item \textbf{Nonabelian consistency
    (Section~\ref{sec:nonabelian}).}
    We address the same consistency problem when
    $N$ is nonabelian. Instead of using linear algebra,
    we exploit the decomposition of $N$ into a direct
    product of simple groups and determine whether
    the constraints imposed on these factors by
    different blocks can be satisfied simultaneously.

    \item \textbf{Running-time analysis
    (Section~\ref{sec:degree-runtime}).}
    The key property of the preceding reductions is
    that, although the consistency constraints involve
    all blocks simultaneously, the recursive computations
    involve only the action on the blocks and on
    individual retained blocks. Combining this property
    with our structural dichotomy for primitive groups,
    we obtain polynomially many recursive invocations
    on domains of size at most $\lceil m^{3/4}\rceil$,
    with $\poly(m,d^{\log d})$ additional gates.
    This completes the proofs of
    Lemma~\ref{lem:newres-degree} and
    Theorem~\ref{thm:improved_iso}.
\end{enumerate}
\paragraph{Relation to previous approaches.}
The use of structural properties of primitive
permutation groups to reduce the complexity of
string isomorphism is central to the classical
algorithms of~\cite{babai,gns,hjr}. Our approach
builds on these ideas, but the requirements of our
recursion are different. In particular, the quantum
reduction of Section~\ref{sec:quantum} makes it possible to process
certain large quotients without making a recursive
invocation for each of their elements. Our goal is
to exploit this advantage while simultaneously
reducing the permutation degree and avoiding
factorial overheads associated with large alternating
groups. This requires adapting the structural
reductions to our quantum cost bounds and ensuring
that the isomorphism constraints on different
blocks can be combined without introducing large
recursive instances. The main contribution of this
section is to achieve these properties simultaneously,
as formalized in Lemma~\ref{lem:newres-degree}.

\subsection{Structure of Primitive Groups}
\label{sec:primitive}
Recall that the quantum reduction of Section~\ref{sec:quantum}
can be applied successively along a composition series,
provided that both the cost of processing individual
factors and the multiplicative overhead of recursion
remain manageable. We first establish a structural
dichotomy for primitive permutation groups: either
their alternating composition factors have sufficiently
small total degree, allowing us to develop an efficient
quantum reduction, or the group admits a faithful
permutation representation on a smaller domain.
\begin{lemma}
\label{lem:degree-primitive}
Let $V\in\Gamma_d$ be a primitive permutation group of degree $b$. Then one can compute in polynomial
time either
\begin{enumerate}
    \item a composition series where the alternating factors $A_{r_1},\ldots,A_{r_k}$ satisfy $     \sum_{i=1}^k r_i = O(\log b)$ or
    \item a faithful action of $V$ on a set $\Lambda$
    of size $O(d\log b)$, together with an equivariant
    injection from the original domain into subsets
    of $\Lambda$ of size at most $\log b$.
\end{enumerate}
\end{lemma}
\begin{proof}
Let $\mu(S)$ denote the minimum faithful permutation
degree of a simple group $S$. 
By Theorem~\ref{thm:composition-degree}, the composition factors
$S_1,\ldots,S_e$ of $V$ satisfy
$    \prod_{i=1}^e\mu(S_i)<b^5. $
Since $|S_i|\leq\mu(S_i)!$, the small factors have
total weight $O(\log b)$. It therefore remains to
consider the alternating factors. Suppose first that $V$ is affine, so that
$V\leq\operatorname{AGL}(a,p)$ and $b=p^a$.
Take $\ell=2$ if $p$ is odd and $\ell=3$ otherwise.
Writing $v_\ell$ for the $\ell$-adic valuation,
the order formula for general linear groups and
the lifting-the-exponent lemma give
\[
    v_\ell(|V|)
    \leq\sum_{j=1}^a v_\ell(p^j-1)
    \leq a v_\ell(p^2-1)+v_\ell(a!)
    =O(\log b).
\]
Since $v_\ell(|A_r|)=\Omega(r)$ and the order of
$V$ is the product of the orders of its composition
factors, the bound $v_\ell(|V|)=O(\log b)$ implies
that the alternating composition factors have
degree $O(\log b)$.

If $V$ is not affine, the O'Nan--Scott classification
\cite[Section~3.1]{gns} shows that its socle is a
direct product $D=S^t$ of isomorphic nonabelian
simple groups. Conjugation by elements of $V$
permutes these $t$ factors and induces automorphisms
on the individual factors. By the Schreier conjecture,
the outer automorphism group of $S$ is solvable.
Consequently, all alternating composition factors
of $V/D$ arise from its induced permutation group
on the $t$ factors. Since $v_2(t!)=O(t)$ and
$t=O(\log b)$ by Theorem~\ref{thm:composition-degree},
these alternating factors have total degree
$O(\log b)$.
It remains to consider the case where the socle is
$D=A_r^t$ with $r\geq7$, since alternating factors
of bounded degree contribute only $O(t)$.
By the O'Nan--Scott classification
\cite[Section~3.1]{gns}, either
$b\geq |A_r|^{t/2}$, which gives $rt=O(\log b)$,
or the action of $V$ is a product action on $t$
coordinates, each consisting of $s$ points, so that
$b=s^t$. In the latter case, the primitive group $J$
acting on each coordinate has socle $A_r$. By~\cite[Lemma~3.7]{gns}, either
$    r!/2\leq |J|\leq s^{O(\log r)},$ 
which again implies $rt=O(\log b)$, or the action
of $A_r$ on each coordinate is equivalent to its
natural action on the $k$-element subsets of $[r]$,
for some $k\leq r/2$. Here we have assumeed $r>4\log s$, since otherwise
$rt=O(\log b)$ and the first alternative holds.

In the latter case, the original domain consists of
$t$-tuples of $k$-element subsets. We represent
each such tuple $(X_1,\ldots,X_t)$ by the subset
\[
    \bigcup_{i=1}^t(\{i\}\times X_i)
    \subseteq \Lambda,\qquad
    \Lambda=[t]\times[r].
\]
The action of $V$ on these subsets is induced by
a faithful permutation action on $\Lambda$.
Since $r\leq d$ and
$2^{kt}\leq\binom{r}{k}^t=b$, we have
\[
    |\Lambda|=rt\leq d\log b,
    \qquad kt\leq\log b,
\]
establishing the second alternative. All these constructions take polynomial time.
Theorem~\ref{thm:group-algorithms} gives the
composition series, identifies its factors, and
computes the socle, which we decompose into its
simple direct factors using~\cite[Proposition~3.1]{lst25}.
The corresponding coordinate domains are obtained
from the orbits of the remaining factors.
Since $r>4\log s$, we have $k<r/2$, and
\cite[Lemmas~4.4--4.5]{gns} allow us to recover
the subset representations and the induced
permutations of their underlying letters.
\end{proof}

The second alternative of Lemma~\ref{lem:degree-primitive}
provides a permutation representation on
$O(d\log b)$ points, which we exploit in the next
subsection. To handle the first alternative, however,
we need to process the alternating composition factors
efficiently. Since $A_r$ has a faithful permutation
representation on $r$ points, we establish the
following more general quantum reduction.

\begin{lemma}\label{lem:permutation_quotient}
Let $N\trianglelefteq H$. Given
a faithful permutation representation of $H/N$
on $r$ points and coherent access to a quantum
algorithm for computing transporters over $N$
and its inverse, we can compute transporters over
$H$ using $2^{O(r)}$ recursive executions and
$2^{O(r)}\poly(L)$ gates.
\end{lemma}
\begin{proof}
   Let $T\leq S_r$ be the permutation representation
of $H/N$. As in Section~\ref{sec:quantum}, we prepare
the orbit states $\ket{Nx}$ and $\ket{Ny}$ using the
transporter algorithm over $N$. Since $N$ is normal
in $H$, every element of $H$ maps an $N$-orbit state
to another $N$-orbit state, and this action depends
only on its coset modulo $N$. Thus, $T$ acts on a
family of mutually orthogonal orbit states, and
our goal is to compute the transporter between
$\ket{Nx}$ and $\ket{Ny}$ under this action.
For $r\leq3$, we enumerate the quotient directly. Otherwise,
partition the $r$ letters into two sets of size $r/2$ (ignoring rounding) and let $T_0$ be the set-wise stabilizer of the first $r/2$ letters. Since
$        [T:T_0] \leq \binom{r}{r/2} \leq 2^r\ ,$ 
    we will compute the transporters $\Iso_{T_0}(x,g^{-1}y)$ for a complete set of coset representatives $g$. If all these transporters are empty, return $\emptyset$. Otherwise, let $t_1,\ldots,t_k$ be representatives of the nonempty transporters, after multiplying by the corresponding coset representatives. Every nonempty transporter computed over $T_0$
also provides generators for $(T_0)_x$. Thus,
$    \Iso_T(x,y)=\bigsqcup_{i=1}^k t_i(T_0)_x.$ 
Choosing $t_1$ as a representative, we recover
the full transporter $\Iso_T(x,y)=t_1T_x$, where
\[
    T_x=\langle (T_0)_x,t_1^{-1}t_2,\ldots,t_1^{-1}t_k\rangle.
\]
It remains to implement the transporter computations
over $T_0$. Let $K\unlhd T_0$ be the kernel of its
action on the first half of the letters. Then
$K\leq S_{r/2}$ and $T_0/K\leq S_{r/2}$.
As in Section~\ref{sec:recover-transporter}, we recursively compute
transporters over $T_0$ by preparing orbit
states under $K$, comparing them under $T_0/K$,
and lifting the resulting transporter. The orbit-state construction of Section~\ref{sec:quantum}
extends to quantum-valued inputs. Given
sufficiently many copies of $\ket{x}$, prepare
\[
    \frac{1}{\sqrt{|K|}}\sum_{\sigma\in K}
    \ket{\sigma}\ket{\sigma x}^{\otimes k}.
\]
Using additional copies of $\ket{x}$, we compute
the canonical transporter representative
$\tau_{\sigma x}$, replace $\sigma$ by
$\tau_{\sigma x}^{-1}\sigma$, and uncompute
the transporter description. This gives
\[
    \ket{K_x}\otimes
    \frac{1}{\sqrt{|Kx|}}
    \sum_{z\in Kx}\ket{z}^{\otimes k}.
\]
The stabilizer register is then unprepared using
the generators of $K_x$, obtained by comparing
$x$ with itself. All translated input registers used in the
transporter computation, including its reference
registers, are retained as part of the encoded
orbit state. These encoded states are identical
or orthogonal.  
Moreover, quotient elements act by applying
a lift to each of the $k$ registers. Thus,
the quotient computation satisfies the same
input promise as the original computation.

We inductively allow inputs consisting of copies of
mutually orthogonal quantum states, together with
controlled applications of group elements. Let $R_r$
denote the number of copies of each input required
for transporters over subgroups of $S_r$, and put
$a=\lfloor r/2\rfloor$, $b=\lceil r/2\rceil$.
The computation over $T_0$ requires $O(R_a)$
kernel-orbit preparations and $O(r^2)$ additional
kernel transporter computations to recover the full
transporter. By the coherent amplification procedure
of Section~\ref{sec:quantum}, implementing each of these to error
$1/(100(R_a+r^2))$, up to an absolute constant,
requires $O((1+R_b)\log(2+R_a+r))$ input copies.
The encoded orbit state consists of a uniform
superposition of $|z\rangle^{\otimes k}$ over the orbit
of $x$, with $k$ independent of $x$. The untranslated
reference registers are retained separately, and the
stabilizer-generator computation is uncomputed after
unpreparing the stabilizer register. Thus, the encoded
orbit states are identical or orthogonal, and quotient
elements act componentwise on their registers.

Although $T_0$ need not be normal in $T$, we can
reuse the input copies across coset comparisons
by computing the canonical transporter, copying
the answer, uncomputing and undoing the coset
representative. Since there are at most $2^r$
comparisons, amplifying each comparison to precision
$2^{-r}/100$ requires $O(r)$ repetitions.
Consequently,
\[
    R_r\leq r^{O(1)}(1+R_a)(1+R_b)\log(2+R_a).
\]
Writing $u_r=\log(2+R_r)$, a crude induction gives
$u_r=O(r^2)$, and hence
$u_r\leq u_a+u_b+O(\log r)$.
Summing over the balanced recursion tree gives
$u_r=O(r)$, so $R_r=2^{O(r)}$.
Since the number of retained registers and coset
comparisons are both $2^{O(r)}$, the additional gate
complexity, counting applications of group elements
to the original input registers separately, satisfies
$F_r\leq2^{O(r)}(1+F_a+F_b)$.
Thus, $F_r=2^{O(r)}$, giving
$2^{O(r)}\poly(L)$ additional gates.
Preparing the initial orbit states over $N$ and lifting
the resulting transporter to $H$ completes the proof.
\end{proof}
Lemma~\ref{lem:permutation_quotient} reduces the cost
of processing an alternating composition factor $A_r$
from $2^{\Theta(r\log r)}$ to $2^{O(r)}$.
Recall that in the first alternative of
Lemma~\ref{lem:degree-primitive}, the alternating
composition factors have total degree $O(\log b)$.
Consequently, the multiplicative overhead of
processing all these factors is only polynomial in
$b$. To handle the nonalternating composition factors, we use the following~result.
\begin{corollary}[{\cite[Theorem~1.1]{maroti02}}]
\label{cor:nonalternating-order}
Let $S$ be a simple group that is not isomorphic
to an alternating group. Then
$    |S|\leq\mu(S)^{O(\log\mu(S))},$ 
where $\mu(S)$ denotes its minimum faithful permutation degree. In particular, if $S\in\Gamma_d$, then $|S|\leq d^{O(\log d)}$.
\end{corollary}

Combining the above bound with the quantum reduction of
Section~\ref{sec:quantum} for the nonalternating
factors and Lemma~\ref{lem:permutation_quotient} for alternating factors gives the following corollary.
\begin{corollary}
\label{cor:primitive_lifting}
Let $V\in\Gamma_d$ be a primitive permutation group
of degree $b$ satisfying the first alternative of
Lemma~\ref{lem:degree-primitive}.
Suppose $N\trianglelefteq H$ and we are given a
representation of $H/N$ as a subgroup of $V$.
Given access to a transporter algorithm
$\mathcal A_N$ over $N$ and its inverse, we can
compute transporters over $H$ 
using $b^{O(1)}$ recursive invocations and
$\poly(L,d^{\log d})$ additional gates.
\end{corollary}
\begin{proof}
Intersecting a composition series of $V$ with
$H/N$ and taking preimages in $H$ gives a series
\[
    N=H_0\trianglelefteq H_1\trianglelefteq
    \cdots\trianglelefteq H_e=H,
\]
where each $H_i/H_{i-1}$ is isomorphic to a subgroup
of a composition factor $S_i$ of $V$. For nonalternating factors, Corollary~\ref{cor:nonalternating-order} gives
$|S_i|\leq d^{O(\log d)}$, so we apply the quantum
reduction of Section~\ref{sec:quantum}.
For alternating factors $S_i\cong A_{r_i}$,
we instead apply Lemma~\ref{lem:permutation_quotient}.
Including local amplification, the total
multiplicative overhead of these reductions is
\[
    \prod_{S_i\text{ nonalternating}}
    (1+\log|S_i|)^{O(1)}
    \prod_{S_i\cong A_{r_i}}2^{O(r_i)}
    \leq
    \left(\prod_i\mu(S_i)\right)^{O(1)}
    2^{O(\sum_i r_i)}
    =b^{O(1)},
\]
where we use $|S_i|\leq\mu(S_i)!$,
Theorem~\ref{thm:composition-degree}, and the
first alternative of
Lemma~\ref{lem:degree-primitive}.
Each reduction incurs $\poly(L,d^{\log d})$
additional gates. Since the series has
$O(\log b)$ factors, the total additional
gate complexity remains $\poly(L,d^{\log d})$.
\end{proof}

The above corollary concerns primitive groups.
In Section~\ref{sec:abelian}, we will also encounter
groups that need not be primitive but whose large
alternating factors have small total degree.
The following observation allows us to handle
these groups efficiently as well.

\begin{corollary}[Groups with few large alternating factors]
\label{cor:few-alternating}
Let $G\leq S_m$ and $P\geq 6!$.
Suppose every composition factor of $G$ of order
greater than $P$ is an alternating group $A_{r_i}$,
with $\sum_i r_i=O(\log m)$.
Then transporters over $G$ can be computed with
bounded error in time $\poly(L,P)$.
\end{corollary}
\begin{proof}
Consider a chief series of $G$, i.e., a maximal
chain of subgroups normal in $G$.
Each nonabelian chief factor is a direct product
of isomorphic simple groups. For every chief factor
of the form $A_r^t$ with $|A_r|>P$, consider the
conjugation action of $G$ on this factor.
Since $\operatorname{Aut}(A_r)=S_r$ for $r\geq7$,
this action has a faithful permutation representation
of its image on $rt$ points, which can be constructed
using the permutation-representation algorithms
described above.
Combining these actions gives a permutation
representation of degree $\sum_i r_i=O(\log m)$.
Let $K$ be its kernel. By construction, $K$ acts
trivially on every selected chief factor and hence
has trivial intersection with that factor modulo
the preceding subgroup in the chief series.
Intersecting the chief series with $K$ therefore
shows that all composition factors of $K$ have
order at most $P$. 
We compute transporters over $K$ using
Section~\ref{sec:quantum}, and then apply
Lemma~\ref{lem:permutation_quotient} to lift
the transporter to $G$. Since the quotient
has permutation degree $O(\log m)$, this
introduces only polynomial overhead.
\end{proof}

\subsection{Implementing the NewRestriction subroutine}
\label{sec:implementnewres}

Our goal is to restrict the set of candidate
permutations without performing recursive computations
on large domains. To this end, we first choose a block
system that allows us to efficiently handle both the
permutation action on the blocks and the isomorphism
constraints within individual blocks. We then combine
these constraints to obtain a restriction of the
original transporter. Consider a maximal chain of $G$-invariant partitions
of $[m]$, starting with the single-block partition
and successively refining it until every block
consists of a single position. Ideally, we would
like a partition with at most $\sqrt m$ blocks,
each containing at most $\sqrt m$ positions.
However, such a partition need not exist.
Instead, let $\mathcal B_1$ be the first partition
in the chain containing at least $\sqrt m$ blocks,
and let $\mathcal B_0$ be the preceding partition.
We refer to the blocks in $\mathcal B_0$ as
\emph{parents} and those in $\mathcal B_1$ as
\emph{children}.

Let $h$ denote the number of parents, $b$ the number
of children within each parent, and $f$ the size of
each child. By transitivity, these quantities satisfy
\[
    m=hbf,\qquad h<\sqrt m,\qquad f\leq\sqrt m.
\]
Thus, the parent partition has sufficiently few
blocks, while the child partition has sufficiently
small blocks. The difficulty lies in handling the
permutation action between these two levels.
By maximality of the chain, the action $V\leq S_b$
of the setwise stabilizer of a parent on its
children is primitive. We now exploit the structural dichotomy of
Lemma~\ref{lem:degree-primitive} to choose which
of these two partitions to work with:
\begin{itemize}
    \item If $V$ admits an efficiently processable
    composition series, we take $\mathcal B=\mathcal B_0$.
    Although a parent may contain many positions,
    Corollary~\ref{cor:primitive_lifting} allows us
    to reduce comparisons within a parent to
    computations over the subgroup preserving each
    child individually, whose orbits have size
    at most $f$.

    \item Otherwise, we take $\mathcal B=\mathcal B_1$.
    Each block now contains at most $\sqrt m$ positions.
    Although the number of blocks may be large,
    the smaller permutation representation of $V$
    gives a faithful representation of the action
    on all children on $O(hd\log b)$ points.
\end{itemize}
Thus, in either case, we can efficiently handle both
the action on the blocks and the isomorphism constraints
within individual blocks. For each ordered pair of
blocks $B_i,B_j\in\mathcal B$, compute the local~transporter
\begin{align}
    A_{ij}^{x,y}
    :=\{g\in G:gB_i=B_j,\ gx_i=y_j\},
\end{align}
where $x_i=x|_{B_i}$ and $y_j=y|_{B_j}$.
This is obtained by aligning the two blocks and
computing a transporter over the induced action
of the setwise stabilizer of $B_i$. Using the $A_{ij}^{x,y}$'s, we compute similar tables for $(x,x)$, $(y,x)$ and $(y,y)$,
and denote their collection by $A$. The full
transporter is given by
\begin{align}
    \Iso_G(x,y)=\bigcap_i\bigcup_j A_{ij}^{x,y}.
\end{align}
The remaining difficulty is to combine the local
transporters so that a single permutation satisfies
the isomorphism constraints on all blocks simultaneously.
We accomplish this by successively passing to
quotients and imposing the consistency constraints
lost in each quotient. Let $P$ denote the permutation group induced by
$G$ on $\mathcal B$, let $\pi:G\to P$ be the
corresponding homomorphism, and let $K=\ker\pi$
be the subgroup preserving each block individually.
We say that $g\in G$ satisfies $A$ if
$g\in A_{i,\pi(g)(i)}^{x,y}$ for every $i$.
In the subsequent reductions, we also use transporter
tables to compare more general objects indexed by
a set on which $P$ acts. In either case, the tables
satisfy
\[
    1\in A_{ii}^{uu},\qquad
    (A_{ij}^{uv})^{-1}=A_{ji}^{vu},\qquad
    A_{jk}^{vw}A_{ij}^{uv}\subseteq A_{ik}^{uw}.
\]
These properties are preserved when passing to
quotients by normal subgroups of $K$.

We remark that, throughout $\NewRes$, we maintain the property that
for each row of the transporter tables there is an
original block $B_\alpha$ such that every entry $A$
in that row satisfies $AF_\alpha=A$, where
$F_\alpha$ denotes the corresponding pointwise
stabilizer within the block kernel (or its image
in the current quotient). Thus, each row depends
only on the block action and the action on one
original block. This holds for the original tables
by construction and is preserved under quotient
maps and subgroup restrictions. We verify its
preservation under the two consistency procedures
in Sections~\ref{sec:abelian} and~\ref{sec:nonabelian}.
\paragraph{The subroutine $\NewRes(G,A)$.}
Having computed the local transporter tables, our
goal is to either determine the full transporter or
find a proper coset of $G$ containing it. Recall that
$K$ consists of the elements of $G$ that preserve
each block individually. If $K$ is trivial, an
element of $G$ is uniquely determined by its action
on the blocks, and the problem reduces to list
isomorphism. Otherwise, we choose a normal subgroup $N$ contained
in $K$ and pass to the quotient $G/N$, thereby
relaxing the constraints in the transporter tables.
Any restriction obtained in the quotient gives a
valid restriction of the original transporter.
If every element of the quotient satisfies the
relaxed constraints, we instead examine whether
these constraints can be satisfied simultaneously
by a common correction from $N$. The latter problem
is handled differently depending on whether $N$
is elementary abelian or nonabelian. This gives the following implementation of $\NewRes$.
\begin{enumerate}
    \item \emph{Check if all permutations are solutions.}
    If  identity, every generator of $G$ satisfy
    $A$, return~$G$.

    \item \emph{Check whether the block action suffices.}
    If $K=1$, the action on the blocks uniquely
    determines each element of $G$. Solve the resulting
    list isomorphism problem
    $\mathsf{ListIso}(\pi(G),\pi(A))$ and lift the answer to $G$.

    \item \emph{Choose a normal subgroup.}
    Let $\mathsf{Rad}(K)$ be the largest solvable
    normal subgroup of $K$. If it is nontrivial,
    choose a minimal nontrivial normal subgroup $N$
    of $G$ contained in $\mathsf{Rad}(K)$.
    Otherwise, take $N$ to be the product of the
    minimal normal subgroups $D$ of $K$ maximizing
    $|K/C_K(D)|$.
    This choice ensures that $N$ is either elementary
    abelian or a direct product of nonabelian simple
    groups.

    \item \emph{Relax the constraints.}
    Pass to $G/N$ by replacing each table entry
    $A_{ij}^{u,v}$ with its image
    $\overline A_{ij}^{u,v}=A_{ij}^{u,v}N/N$.

    \item \emph{Find a restriction in the quotient.}
    If the identity or any generator of $G/N$ fails
    the relaxed constraints $\overline A$, invoke
    $\NewRes(G/N,\overline A)$ and lift the resulting
    restriction to $G$.

    \item \emph{Recover the original constraints.}
    Otherwise, every element of $G/N$ satisfies the
    relaxed constraints. Determine which of these
    admit a common correction from $N$ using
    $\mathsf{AbelianConsistency}(G,N,A)$ or
    $\mathsf{NonAbelianConsistency}(G,N,A)$,
    according to whether $N$ is abelian or nonabelian.
\end{enumerate}

To complete the implementation of $\NewRes$, it
remains to develop the three subroutines
$\mathsf{ListIso}$, $\mathsf{AbelianConsistency}$
and $\mathsf{NonAbelianConsistency}$. We describe
them in the following sections.
\subsection{List isomorphism}
\label{sec:listiso}
Recall that $\mathsf{ListIso}$ is invoked when
the action on the blocks uniquely determines the
permutation. We must still ensure that this permutation
maps the substrings on the corresponding blocks
correctly. Thus, unlike ordinary string isomorphism,
we need to account for the action on both the positions
and the values of a list. This motivates the following
generalization, related to generalized string
isomorphism~\cite{neuen2022hypergraph}.
\begin{definition}[List isomorphism]
Let $H$ act on an index set $I$ and a set of values
$\mathcal X$. Given two lists $x,y\in\mathcal X^I$,
compute
\[
    \mathsf{ListIso}_H(x,y)
    :=\{g\in H:gx_i=y_{g(i)}\text{ for every }i\in I\}.
\]
The input specifies four local transporter tables,
where $A_{ij}^{u,v}=\{g\in H:gu_i=v_j\}$ for
$u,v\in\{x,y\}$.
\end{definition}
Our approach is to reduce list isomorphism to ordinary
string isomorphism and coset intersections. The cost
of this reduction, however, depends on the length of
the lists. For long lists, we first use the structural
dichotomy of Lemma~\ref{lem:degree-primitive} to reduce
the number of entries involved in each comparison.
The quantum reductions established earlier apply
here as well: choosing a reference value with
stabilizer $C$ in each orbit allows us to represent
the values by canonical cosets $aC$, on which $H$
acts by left multiplication. We first describe
the reduction for short lists.

\textbf{Comparing short lists.}
Let $H\leq S_n$ and $\pi:H\to T\leq S_q$ denote
the action on the indices. Color each entry according
to its orbit under $H$, as determined by the transporter
tables. Let $\tau_0T_u$ be the transporter between
the resulting color strings under $T$; if it is empty,
return $\varnothing$. Allowing each local comparison to be solved independently
gives the following coset in the wreath product~$H^q\rtimes T$:
\[
    C=\{((g_i)_i,\tau):
    g_i\in A^{x,y}_{i,\tau(i)}\text{ for every }i\}.
\]
A representative is obtained by choosing
$a_i\in A^{x,y}_{i,\tau_0(i)}$ independently.
Generators of the stabilizer of the source list
in $H^q\rtimes T$ are obtained from
$\prod_i A^{x,x}_{ii}$ together with lifts of
the generators $\tau$ of $T_u$, obtained by choosing
$g_i\in A^{x,x}_{i,\tau(i)}$ independently.
 To impose that the same permutation satisfies
every comparison, intersect $C$ with the subgroup
$\{((g,\ldots,g),\pi(g)):g\in H\}$ and project the
answer onto any copy of $H$. Thus, list isomorphism
reduces to one string isomorphism problem on $q$
positions and one coset intersection in degree $qn$.
The latter is computed using the paired transporter
problem of Theorem~\ref{thm:improved_iso}: intersecting two cosets $aA$ and $bB$
amounts to solving $uv^{-1}=a^{-1}b$ for
$(u,v)\in A\times B$, projecting the answer onto
its first coordinate and multiplying by~$a$.

\textbf{Comparing longer lists.}
The preceding reduction introduces $q$ copies of the
permutation domain. To avoid this overhead for long
lists, we process the orbits successively and combine
the transporter tables along a maximal chain of block
systems. When combining $b$ blocks, the induced action
of the parent stabilizer is primitive, and we apply
Lemma~\ref{lem:degree-primitive}.
In the first alternative, Corollary~\ref{cor:primitive_lifting}
reduces the computation to the subgroup preserving
each block individually, where combining the transporters
amounts to coset intersections.
In the second alternative, each block $i$ is represented
by a subset $T_i$ of a domain $\Lambda$, with
$|\Lambda|=O(d\log b)$ and $|T_i|\leq\log b$.
For each $R\subseteq T_i$, let $I_R=\{j:R\subseteq T_j\}$.
There are at most $b^2$ such subsets. We compute
transporters between these collections in decreasing
order of $|R|$, starting with individual blocks.
Since the representations have equal size, whenever
$R$ is a proper subset of a block representation, we have
\[
    I_R=\bigcup_{\alpha\in\Lambda\setminus R}
        I_{R\cup\{\alpha\}}.
\]
To compare $I_R$ and $I_{R'}$, first restrict to
permutations mapping $R$ to $R'$ and then compare
their one-letter extensions using the previously
computed transporter tables (including empty collections).
This is a short-list comparison on at most
$O(d\log b)$ entries. Requiring a common permutation
ensures consistency across overlapping collections.
Continuing until $R=R'=\varnothing$ gives the desired
transporter.
Thus, longer lists reduce to polynomially many
short-list comparisons and coset intersections,
without introducing a number of copies proportional
to the original list length.

Thus, using the structural dichotomy and quantum
reduction established earlier, we reduce list
isomorphism to polynomially many string isomorphism
and coset intersection problems, without introducing
a large permutation domain for each list entry.
This completes the implementation of $\NewRes$
when the kernel of the block action is trivial.
We next consider the case of a nontrivial kernel.

\paragraph{The paired transporter problem.}
The consistency procedures developed in the following
subsections require computing \emph{intersections of cosets}.
As discussed earlier, these can be expressed as paired
transporter problems. We therefore extend the above
reduction to solving $uv^{-1}=z$ for $(u,v)\in J\leq G\times G$.
Using the same block system of $G$, we first impose
the constraint on the action on the blocks by solving
$\pi(u)\pi(v)^{-1}=\pi(z)$ in the smaller permutation
representation. If the answer is nonempty, lift
a representative $(a,b)$, restrict to the resulting
subgroup, and replace $z$ by $a^{-1}zb$. 
The remaining pairs induce the same permutation of
the blocks, while $z$ preserves each block individually.
We can therefore apply the preceding reductions to
lists of bijections between two copies of each block,
taking the identity and $z$ as the source and target
lists, under the action $c\mapsto ucv^{-1}$.
After aligning the blocks, a local constraint
$ucv^{-1}=c'$ is equivalent to the paired transporter
equation $u(cvc^{-1})^{-1}=c'c^{-1}$ over the induced
permutation group on that block. If we retain the
parents, we first apply
Corollary~\ref{cor:primitive_lifting} to the child
actions in both coordinates, reducing the computation
to paired transporters on individual children.
The consistency reductions are otherwise unchanged:
each comparison retains the block action and two
copies of one original block. Thus, the paired problem
introduces only a constant factor in the recursive
permutation~degree.
\subsection{Abelian consistency}
\label{sec:abelian}
Recall that $\mathsf{AbelianConsistency}$ is invoked
when $N$ is elementary abelian and every element of
$G/N$ satisfies the reduced transporter tables.
Although each block admits a correction $n_i\in N$
satisfying $gn_ix_i=y_{\pi(g)(i)}$, an isomorphism
requires a common correction across all blocks.
Our goal is to determine which cosets $gN$ admit
such a correction.We use the reduction from the proof of
\cite[Theorem~A.20]{hjr} to express this consistency
problem as an affine transporter problem.
Let $J_i=N\cap A_{ii}^{x,x}$ and identify the orbit
$Nx_i$ with the vector space $N/J_i$, taking $x_i$
as the origin. Thus, independent corrections on
the blocks are represented by vectors in
$U=\bigoplus_i N/J_i$, whereas common corrections
are represented by the image of the linear map
$\delta(n)=(n+J_i)_i$.
The action of $G$ on $U$ is affine and induces
an affine action of $G/N$ on $W=U/\delta(N)$.
Writing $w\in W$ for the vector representing
the target, we obtain
\[
    \Iso_G(x,y)\cap gN\neq\emptyset
    \quad\Longleftrightarrow\quad
    (gN)\cdot 0=w.
\]
If every element of $G/N$ satisfies this comparison,
we recover the full transporter as in
Section~\ref{sec:recover-transporter}, using linear
algebra to find the corrections. Otherwise, it
suffices to find a proper restriction of the
affine transporter and lift it to $G$.

At a high level, we accomplish this by
\begin{itemize}
    \item Constructing projections onto subspaces associated with
    individual blocks such that the projected affine transporters
    can be computed locally and combined using $\ListIso$ to
    recover the global affine transporter.
    \item Computing these local affine transporters by exploiting
    the structure of the underlying linear representation to
    reduce to groups with few large alternating factors, allowing us to apply Corollary~\ref{cor:few-alternating}
in conjunction with $\mathsf{ListIso}$.
\end{itemize}

\paragraph{Reducing to individual blocks.}
The difficulty is that $W$ incorporates constraints
from all blocks, whereas our recursive computations
must involve only individual blocks. We first
simplify the affine comparison and then express
it in terms of projections associated with the
original blocks.

Write $Q=G/N$ and express its affine action as
$g\cdot v=\rho(g)v+c(g)$, where $\rho(g)$ and
$c(g)$ describe the linear action and translation,
respectively. If $X$ is a proper nonzero invariant
subspace, first consider the comparison on $W/X$.
If some element fails, retain this comparison;
otherwise, restrict the comparison to $X$.
In either case, all solutions are retained,
some element still fails, and the dimension
decreases. By Theorem~\ref{thm:invariant-subspaces},
we may thus assume that the linear action on $W$
is~irreducible.

Let $M=K/N$ and $Z=\ker(\rho|_M)$, computed using
Theorem~\ref{thm:linear-algorithms} over the
original permutation group. Since $Z$ acts by
translations and is normal in $Q$, irreducibility
implies that $c(Z)$ is either $W$ or $\{0\}$.
In the former case, we recover the transporter
using linear algebra and
Section~\ref{sec:recover-transporter}.
Otherwise, the affine action of $M$ factors
through $M_0=\rho(M)$. If $M_0=1$, the comparison
depends only on the block action and is solved
using Lemma~\ref{lem:local-affine-transporter}
below. For $M_0\neq1$, the following lemma
provides the required projections.

\begin{lemma}
\label{lem:abelian-local-projections}
There exist efficiently computable projections
$P_i$ on $W$ such that every vector $v$ is determined
by $(P_iv)_i$. Moreover, the projected affine action
from $P_iW$ to $P_jW$, for a permutation mapping
$B_i$ to $B_j$, depends only on the block action
and the action on the original block $B_i$.
\end{lemma}
\begin{proof}
Let $M_i$ be the image in $M_0$ of the subgroup
$F_i$ fixing $B_i$ pointwise. By
Theorem~\ref{thm:linear-algorithms}, the restriction
of $W$ to $M_0$ is completely reducible.
Since $M_i\trianglelefteq M_0$, we have
$W=W^{M_i}\oplus[M_i,W]$. Let $P_i$ be the
projection onto the fixed subspace $W^{M_i}$
along $[M_i,W]$, computable by linear algebra.
Let $E$ be the preimage of $N$ in $K_0$.
Successively intersecting $E$ with the $F_i$
gives a normal series ending in the trivial group,
each successive quotient being centralized by the
corresponding $F_i$. Taking images in $N$, every
irreducible constituent of $N$ under $K_0$ is
therefore fixed by some $F_i$. The same holds
for $W$, which is a subquotient of a direct sum
of copies of $N$ under $K_0$. Consequently,
$\bigcap_i\ker P_i=\{0\}$.

It remains to show that the translations also
respect these projections. For $z\in M_i$, let
$D$ be a minimal nontrivial normal subgroup of
$M_0$. If $D\leq M_i$, then $D$ fixes $P_ic(z)$.
Otherwise, $D$ centralizes $M_i$, so comparing
the translation terms of $hz$ and $zh$, for
$h\in D$, gives
\[
    (h-I)P_ic(z)=P_i(z-I)c(h)=0.
\]
Thus, $P_ic(z)$ is fixed by the socle of $M_0$,
which is nontrivial and normal in $\rho(Q)$.
By irreducibility and faithfulness its fixed
space is zero, so $P_ic(z)=0$.
Hence $P_i(f\cdot v)=P_iv$ for $f\in M_i$.
If $g$ maps $B_i$ to $B_j$, then
$P_j\rho(g)=\rho(g)P_i$, giving
\[
    P_j((gf)\cdot v)
    =\rho(g)P_i(f\cdot v)+P_jc(g)
    =P_j(g\cdot v).
\]
The projected comparison is therefore invariant
under right multiplication by elements of $F_i$,
establishing locality.
\end{proof}

By Lemma~\ref{lem:abelian-local-projections},
it suffices to compute the transporter tables
between the projected vectors $P_i0$ and
$P_j\overline w$. We can then combine these
constraints using $\mathsf{ListIso}$. It remains
to compute the individual affine transporters
without enumerating the underlying vector space.
We achieve this by reducing to groups with few
large alternating factors, allowing us to use
Corollary~\ref{cor:few-alternating}.

\begin{lemma}
\label{lem:local-affine-transporter}
Each local affine transporter can be computed using
polynomially many local list isomorphism comparisons
and $\poly(m,d^{\log d})$ additional gates.
\end{lemma}

We prove this lemma for the remaining part of this section. Write the affine action as $g\cdot v=\rho(g)v+c(g)$
on an $a$-dimensional space $W$ over $\F_\ell$.
For solvable acting groups, we directly apply
Theorem~\ref{thm:solvable-affine}.
Otherwise, if the linear action is reducible,
first compute the affine transporter in the
quotient by a proper invariant subspace $X$.
If nonempty, lift its representative, restrict
to its stabilizer and translate the target back.
The remaining comparison is within an affine
space parallel to $X$. Thus, the two recursive
comparisons have dimensions $\dim X$ and
$a-\dim X$. For irreducible comparisons,
we either solve the translation constraints
over $\ker\rho$ or pass to $Q=\rho(H)$,
where $H$ is the acting group. By Theorem~\ref{thm:linear-algorithms}, we can compute
the isotypic decomposition under any normal subgroup.
If there are $j>1$ components, computing their
transporter tables and combining them using
$\mathsf{ListIso}$ requires at most $4j^2$ comparisons
of dimension $a/j$. Together with the invariant
subspace reduction, this gives a polynomial-size
dimension recursion, since $k^9+(a-k)^9<a^9$ and
$4j^2(a/j)^9\leq a^9/2$. We may therefore assume
that the normal subgroups considered below act
homogeneously, i.e., their irreducible constituents
are isomorphic.

\textbf{Isolating the large alternating factors.} 
We first identify the parts of $Q$ whose alternating
factors already have sufficiently small total degree.
Starting with $D=1$, put $A=Z(D)$ and $C=C_Q(D)$.
While $C/A$ has nontrivial solvable radical, let
$E'/A$ be its last nontrivial derived subgroup
and replace $D$ by $DE'$. Since $E'$ centralizes
$D$, $[E',E']\leq A$ and $D\cap E'=A$, each step
enlarges $D$ while maintaining $[D,D]\leq Z(D)$.

By homogeneity and Schur's lemma, $A$ generates
a field. Representatives of $D/A$ are simultaneous
eigenvectors under conjugation by $D$, with distinct
characters $x\mapsto[x,g]$ since $Z(D)=A$.
Their linear independence gives $|D/A|\leq a^2$.
The kernel of the action of $Q/C$ on $A$ and $D/A$
embeds into $\operatorname{Hom}(D/A,A)$ and is
therefore abelian. Since $A$ is cyclic, the
nonabelian factors arise from general linear groups
on the prime-power layers of $D/A$. The valuation
argument of Lemma~\ref{lem:degree-primitive}
therefore bounds their total alternating degree
by $O(\log(a+1))$.

Write $P_0/A=\operatorname{Soc}(C/A)=\prod_{i=1}^t S_i$
and let $L_i$ be the terminal derived subgroup of
the preimage of $S_i$. These are commuting perfect
central extensions. By homogeneity and
Theorem~\ref{thm:product-representations},
$t\leq\log a$. It remains to handle the large
alternating factors among the $S_i$.

\paragraph{Choosing a small collection of letters.}
Our next goal is to find a projection of $W$
on which most of these alternating factors act
trivially, while ensuring that its translates
together determine the original vector. For each remaining large alternating factor
$S_i=A_{r_i}$, let $\Lambda_i$ be its natural
set of letters. For each five-set $T\subseteq\Lambda_i$,
let $D_T$ be the terminal derived subgroup of the
preimage of $\operatorname{Alt}(T)$ in $L_i$.
For a set of letters $B$, define
\[
    D(B)=\langle D_T:T\cap B=\emptyset\rangle,
    \qquad U_B=[D(B),W].
\]
Starting with $B=\emptyset$ and a nonzero linear
functional $\phi$, repeatedly replace $(\phi,B)$
by $(\phi(g-I),B\cup T)$ whenever $T$ is disjoint
from $B$ and some generator $g$ of $D_T$ satisfies
$\phi(g-I)\neq0$. At termination, $\phi$ is nonzero
and fixed by $D(B)$, so $U_B\subseteq\ker\phi\neq W$.
The following lemma bounds both the size of $B$
and the number of its translates that we must
consider.

\begin{lemma}
\label{lem:degree-active}
We have $|B|\leq5\log a$ and $|QB|=a^{O(1)}$.
\end{lemma}
\begin{proof}
For commuting perfect groups $E_i$, let $I_i$
be the span of $g-I$ for $g\in E_i$.
Perfectness gives $I_i^2=I_i$, since
$g\mapsto g-I$ modulo $I_i^2$ is a homomorphism
into an additive group. Thus, $I_J=\prod_{i\in J}I_i$
is an idempotent ideal in the algebra generated
by the $E_i$, and if nonzero must act nontrivially
on some simple constituent. By
Theorem~\ref{thm:product-representations}, over a
splitting field, a simple constituent $U$ on which
the factors indexed by $S(U)$ act nontrivially
has dimension at least $2^{|S(U)|}$. Hence,
counting constituents with multiplicity,
\[
    |\{J:I_J\neq0\}|
    \leq\sum_U2^{|S(U)|}
    \leq\sum_U\dim U=a.
\]
The $r=|B|/5$ greedy choices give a nonzero product
of $r$ commuting ideals, so all its subproducts
are nonzero and $2^r\leq a$.
 Fix $b_i=\lfloor r_i/5\rfloor$ disjoint five-sets
in each $\Lambda_i$. Let $\mathcal P$ consist
of the profiles $\mathbf k=(k_i)_i$ of translates
of $B$, where $5k_i$ letters lie in $\Lambda_i$.
By conjugation within the alternating factors,
each profile yields $\prod_i\binom{b_i}{k_i}$
distinct index sets with nonzero products.
Consequently,
$\sum_{\mathbf k\in\mathcal P}\prod_i\binom{b_i}{k_i}
\leq a$. Since $\sum_i k_i=r$ and
$\binom{r_i}{5k_i}\leq(2e)^{5k_i}
\binom{b_i}{k_i}^5$, we obtain $|QB|\leq a^{O(1)}$.
\end{proof}
By irreducibility, the projections onto $W/U_{B'}$,
for $B'\in QB$, have trivial common kernel.
We compute their transporter tables by aligning
$B'$ with $B$ and comparing vectors in $W/U_B$
under $Q_B$. The subgroup $D(B)$ acts trivially
on this quotient, including its translations by
perfectness. Moreover, $Q_B/D(B)$ has large
alternating factors of total degree $O(\log(a+1))$:
the action on $B$ contributes $O(|B|)$, the factors
above $C$ contribute $O(\log(a+1))$, and those in
$C/P_0$ contribute $O(t)$ by Schreier's conjecture.
The alternating groups on $\Lambda_i\setminus B$
are removed by $D(B)$.

\paragraph{Realizing the affine comparison as string isomorphism.}
We have reduced the comparison to a group with
few large alternating factors. To invoke
Corollary~\ref{cor:few-alternating}, it remains
to realize the affine action as a permutation
action on polynomially many points.

Write $G=G_0/R$ and $N=E/R$, and let $S$ be
a Sylow $\ell$-subgroup of $E$. By the Frattini
argument, $Y_1=N_{G_0}(S)$ maps onto $G_0/E$,
while $S$ maps onto $N$. Let $\mathfrak a$
be the nilpotent algebra spanned by $P_g-I$
for $g\in S$, where $P_g$ is the permutation
matrix of $g$. Define $S_j=\{g\in S:P_g-I\in\mathfrak a^j\}$.
The map $g\mapsto P_g-I$ modulo $\mathfrak a^{j+1}$
identifies $S_j/S_{j+1}$ with a subspace of
$\mathfrak a^j/\mathfrak a^{j+1}$.
This filtration is invariant under $Y_1$ and
computable in polynomial time. 
Taking its image in $N$ shows that every irreducible
constituent of $N$ occurs in $\F_\ell^{\Omega^2}$.
Since the original irreducible representation
is a subquotient of $N\otimes\F_\ell^I$, it occurs
in $\F_\ell^{\Omega^2\times I}$, where $I$ is the
index set of the list. The corresponding subquotient
is obtained using Theorems~\ref{thm:invariant-subspaces}
and~\ref{thm:linear-algorithms}. The group
$Y=\{(u,g)\in Y_1\times G_0:uE=gE\}$ retains
the original permutation action and realizes
the required modules as subquotients of a
polynomial-dimensional permutation module
$\F_\ell^\Xi$.

Restrict $Y$ to the preimage of $Q_B$, let $Z$
be the preimage of $D(B)$, and take
$Y_0=N_Y(S')$ for a Sylow $2$-subgroup $S'$ of $Z$.
By the Frattini argument, $Y_0$ maps onto $Y/Z$.
Since $(Y_0\cap Z)/S'$ has odd order,
$Y_0\cap Z$ is solvable by the Feit--Thompson
theorem~\cite{feitthompson63}. Hence $Y_0$
inherits the bound on large alternating factors.
Finally, realize $W/U_B$ as a subquotient $U_1/U_2$
of $\F_\ell^\Xi$, with translation map $\overline c$.
The group
\[
    \{(w,g)\in U_1\rtimes Y_0:
                w+U_2=\overline c(g)\}
\]
acts on $\Xi\times\F_\ell$ by
$(\xi,z)\mapsto(g\xi,z+w(g\xi))$, together with
the faithful action of $Y_0$. Comparing the graphs
of vector representatives gives exactly the affine
transporter modulo $U_2$. This construction has
polynomial permutation degree and introduces only
cyclic composition factors of order $\ell$.
Corollary~\ref{cor:few-alternating} therefore
computes each projected comparison in
$\poly(m,d^{\log d})$ time. Projecting the resulting
transporters, adjoining the removed kernel to
their stabilizers, and combining them using
$\mathsf{ListIso}$ completes the proof of
Lemma~\ref{lem:local-affine-transporter}. By Lemma~\ref{lem:abelian-local-projections},
the resulting tables preserve locality. Since
some element fails the affine comparison, invoking
$\NewRes$ on these tables over $G/N$ and lifting
its answer gives the desired restriction. This
completes the implementation of
$\mathsf{AbelianConsistency}$.
\subsection{Nonabelian consistency}
\label{sec:nonabelian}
Recall that $\mathsf{NonAbelianConsistency}$ is
invoked when $\operatorname{Rad}(K)=1$ and every
element of $G/N$ satisfies the reduced transporter
tables. As in the abelian case, we seek a common
correction across all blocks. We exploit the direct
product structure of $N$ by first imposing constraints
on individual factors and then ensuring consistency
between them. All group computations below use
Theorem~\ref{thm:quotient-algorithms}.

At a high level, we accomplish this by
\begin{itemize}
    \item Exploiting the direct product structure of $N$ to impose
    consistency across all blocks on each individual factor using
    $\ListIso$, temporarily ignoring dependencies between factors.
    \item Use Scott's lemma to encode dependencies between factors
    as a graph of isomorphisms. Since a correction on one factor
    determines the corrections throughout its connected component,
    we use $\ListIso$ to determine which corrections extend
    consistently to the entire component.
\end{itemize}

\paragraph{Structure of $N$.}
Recall that $N$ is the product of the minimal normal
subgroups $D$ of $K$ maximizing $|K/C_K(D)|$.
Let $\mathcal D$ denote this collection and put
$Q_D=K/C_K(D)$. Since $\operatorname{Rad}(K)=1$,
the members of $\mathcal D$ are commuting direct
products of isomorphic nonabelian simple groups.
Conjugation by $K$ permutes the simple factors of
each $D$ transitively, while conjugation by $G$
permutes the members of $\mathcal D$. The latter
action depends only on $p=\pi(g)$, and we write
$pD$ for the image of $D$. The following lemma
allows us to compute the action on each factor
by retaining only the block action and the action
on one original block. Its second assertion will
allow us to characterize the dependencies between
different factors.

\begin{lemma}
\label{lem:na-factor}
For every $D\in\mathcal D$, some $F_\alpha$ lies
in the kernel of $K_0\to Q_D$. Moreover, $K/N$
has no quotient isomorphic to $Q_D$.
\end{lemma}
\begin{proof}
Every nontrivial normal subgroup of $Q_D$ contains
the perfect minimal normal subgroup
$\operatorname{Inn}(D)$. Hence, under any surjection
onto $Q_D$, a collection of normal subgroups with
trivial intersection cannot all have nontrivial
images, as their iterated commutator would have
nontrivial image. Applying this observation to
the subgroups $F_\alpha$ proves the first claim.
Since the centralizers of the minimal normal
subgroups of $K$ intersect trivially, the same
argument shows that any surjection $K/N\to Q_D$
factors through $Q_E$ for some minimal normal
subgroup $E$ of $K$. Maximality of $|Q_D|$ implies
$Q_E\cong Q_D$ and $E\in\mathcal D$, contradicting
$E\leq N$ and the nontrivial image of $E$ in $Q_E$.
\end{proof}

\paragraph{Constraints on individual factors.}
Our first step is to determine which corrections
on each factor satisfy the constraints on all
blocks, without yet requiring compatibility between
different factors. For $D,D'\in\mathcal D$ and
$u,v\in\{x,y\}$, define
\begin{equation}
\label{eq:na-unary}
    U^{uv}_{DD'}
    =\{g\in G:pD=D',\
    g\in A^{uv}_{i,p(i)}C_K(D)
    \text{ for every }i\}.
\end{equation}
These tables impose only the constraints on $D$,
since the other factors of $N$ centralize $D$.
The transporter identities are preserved since
conjugation by $g$ maps $C_K(D)$ to $C_K(pD)$.
By Lemma~\ref{lem:na-factor}, some $F_\alpha$
has image contained in $C_K(D)$, so
$U^{uv}_{DD'}F_\alpha=U^{uv}_{DD'}$.
We compute these tables using $\mathsf{ListIso}$
on the entries multiplied by $C_K(D)$, retaining
only the block action and the action on $B_\alpha$
and combining the answers over all alignments.
We then combine the constraints as described
at the end of this subsection, proceeding below
only if every element of $G$ satisfies them.

\paragraph{Constraints between factors.}
Although we have now imposed the constraints on
each factor separately, the corrections on different
factors may still be incompatible. To understand
these dependencies, we examine the stabilizers
of the individual block entries within $N$.
Put $J_i^u=N\cap A_{ii}^{uu}$ and
$K_i^u=K\cap A_{ii}^{uu}$. Since all elements satisfy
both the reduced tables and the individual-factor
constraints, $K_i^uN=K$ and $K_i^uC_K(D)=K$ for
every $D\in\mathcal D$. Thus, the image of $J_i^u$
in $Q_D$ is normal and contained in
$\operatorname{Inn}(D)$. If this image were trivial,
we would obtain a surjection
$K/N\cong K_i^u/J_i^u\to Q_D$, contradicting
Lemma~\ref{lem:na-factor}. Hence $J_i^u$ projects
onto every $D\in\mathcal D$.

By Scott's lemma (Theorem~\ref{thm:scott}),
$J_i^u$ is a product of diagonal subgroups, none
linking two simple factors of the same $D$.
Since $K_i^u$ normalizes $J_i^u$ and acts transitively
on the simple factors of each $D$, any matching
between factors of $D$ and $E$ is bijective.
Consequently, the projection of $J_i^u$ onto
$D\times E$ is either the full product or the graph
of an isomorphism $\theta_e^u:D\to E$.
These pairwise projections determine $J_i^u$.
Thus, any dependency between two factors can be
expressed by an isomorphism between them.

We represent these dependencies by a graph on
$\mathcal D$, with an edge $e=(i,D,E)$ for each
such isomorphism and its inverse. The labels are
computed by projecting and lifting generators of
$J_i^u$. Since every element satisfies the reduced
tables, $p=\pi(g)$ maps the graph for $x$ to that
for $y$, sending $e$ to $pe=(p(i),pD,pE)$.
Write $g_D:D\to pD$ for the conjugation map
induced by $g$. The following lemma shows that
the remaining isomorphism constraints are precisely
the constraints imposed by the edge labels.

\begin{lemma}
\label{lem:na-edge}
An element $g\in G$ is an isomorphism if and only if
\begin{equation}
\label{eq:na-edge}
    g_E\theta_e^x=\theta_{pe}^y g_D
    \quad\text{for every edge }e=(i,D,E).
\end{equation}
Within a coset $gN$, a correction on one vertex
uniquely determines the corrections on its
connected component, whenever they exist.
\end{lemma}
\begin{proof}
Equation~\eqref{eq:na-edge} is equivalent to
$gJ_i^xg^{-1}=J_{p(i)}^y$ for every $i$.
Each $J_i^x$ is self-normalizing in $N$, since
$(a,b)$ normalizes the graph of $\theta:D\to E$
only if $b=\theta(a)$, by centerlessness of $E$.
Choose $n_i\in N$ satisfying $gn_ix_i=y_{p(i)}$.
If~\eqref{eq:na-edge} holds, both $g$ and $gn_i$
conjugate $J_i^x$ to $J_{p(i)}^y$, so $n_i\in J_i^x$
and hence $gx_i=y_{p(i)}$. The converse follows
by conjugating the stabilizers.
Comparing~\eqref{eq:na-edge} for $gn$ and $gn_i$,
where $n_D$ denotes the coordinate of $n$ on $D$,
gives the condition
\begin{equation}
\label{eq:na-propagate}
    n_E=n_{i,E}\theta_e^x(n_{i,D}^{-1}n_D).
\end{equation}
A correction at one vertex therefore determines
the corrections along a spanning tree, with the
remaining edges checking their consistency.
\end{proof}

\paragraph{Extending a map from one factor.}
The advantage of Lemma~\ref{lem:na-edge} is that
we need not search simultaneously for corrections
on all factors. Instead, we determine which maps
on one vertex extend consistently to its entire
connected component. We call this vertex its root.
Let $\mathcal R^{uv}_{RR'}$ consist of the elements
$g$ with $pR=R'$ for which $g_R$ extends to maps
$\varphi_D:D\to pD$ satisfying~\eqref{eq:na-edge}
throughout the component of $R$, with $x,y$
replaced by $u,v$. Since extensions compose and
invert, these form transporter tables.

To compute these tables using $\mathsf{ListIso}$,
we first represent the isomorphisms labeling the
edges as permutations. Identify simple factors
connected by edge labels and generator actions
with common reference factors.
By Theorem~\ref{thm:automorphism-representation},
we obtain disjoint polynomial-size permutation
domains $X(D)$ faithfully representing the edge
labels and conjugation maps. Introduce an identity loop at each vertex and
extend the maps outward from the root. The only
obstruction to extending a map is that different
edges reaching the same vertex may prescribe
different maps. For an edge $e:D\to E$ whose source
map is determined, the pair $(e,a)$, $a\in X(D)$,
maps to $(pe,\varphi_D(a))$. Consistency is therefore
equivalent to preserving the relation
\[
    (e,a)\sim_z(e',a')
    \iff \theta_e^z(a)=\theta_{e'}^z(a'),
    \qquad z\in\{u,v\}.
\]
We impose this using $\mathsf{ListIso}$ on ordered
pairs colored by whether the relation holds.
Identity loops ensure agreement with previously
determined maps. The new maps are given by
$\varphi_E=\theta_{pe}^v\varphi_D(\theta_e^u)^{-1}$.
Their uniqueness ensures that extensions compose
on the surviving subgroup. Maintaining the
transporter coset, we continue until every edge
has been checked. Crucially, although these constraints involve
the entire component, the extension depends
only on $p$ and $g_R$. By Lemma~\ref{lem:na-factor},
some $F_\alpha$ centralizes $R$, so
$\mathcal R^{uv}_{RR'}F_\alpha
=\mathcal R^{uv}_{RR'}$. Thus, as for $U$, these
comparisons retain only the block action and the
action on one original block.

\paragraph{Combining the constraints.}
It remains to combine the constraints represented
by the tables $U$ and $\mathcal R$, either obtaining
a proper restriction in $G/N$ or recovering the
transporter in $G$. For either family
$T\in\{U,\mathcal R\}$, project the tables to $G/N$.
If the identity or any generator fails the projected
constraints, invoke $\NewRes$ and lift its answer.
Otherwise, each coset $gN$ admits a correction
at every root, obtained by intersecting its table
entry with $gN$ and projecting the correction onto
the root factor. For $U$, each factor is a separate
root; for $\mathcal R$, extend the corrections
using~\eqref{eq:na-propagate}. Different components
can be corrected independently.

We recover the transporter as in Section~\ref{sec:recover-transporter},
correcting a representative for the cross tables
and lifts of generators of $G/N$ for the source
stabilizer tables. The stabilizer within $N$ is
generated by extending generators of the root
projections of $T^{xx}_{RR}\cap N$, independently
for each component. For $U$, return the result if
it is a proper restriction, and otherwise proceed
to the constraints between factors. For
$\mathcal R$, the result is the full transporter
by Lemma~\ref{lem:na-edge}.

Since $|\mathcal D|\leq\log|K|$ and the graph and
its permutation representations have polynomial
size, the procedure requires polynomially many
local list comparisons and at most one further
invocation of $\NewRes$ over $G/N$. Thus, we have
imposed the consistency constraints across all
blocks while retaining only the block action
and the action on one original block, completing
the implementation of $\mathsf{NonAbelianConsistency}$.

\subsection{A quantum FPT algorithm with quasipolynomial degree dependence}
\label{sec:degree-runtime}

We now complete the proof of Lemma~\ref{lem:newres-degree}
and Theorem~\ref{thm:improved_iso}.
For an intransitive instance, process the orbits as
in Section~\ref{sec:classical-recursion}. Orbits of size at most $\lceil
s^{3/4}\rceil$ are handled recursively, while larger
orbits are processed using $\NewRes$ within the
current invocation. For the paired problem, use
the orbits of the ambient group and update the
target by $z\leftarrow a^{-1}zb$ after lifting a
representative $(a,b)$.

\textbf{Degree of recursive instances.}
By the locality property established in
Sections~\ref{sec:abelian} and~\ref{sec:nonabelian},
each local comparison retains only the block action
and one original block. For retained parents, we
first apply Corollary~\ref{cor:primitive_lifting}
to the action on the children, before introducing
the copies required by list isomorphism.
The resulting orbits have size at most $\max\{h,f\}$.
For retained children, the top action has degree
$O(hd\log b)$ and each block has size $f$.
Since $h,f\leq\sqrt s$, in either case the orbit
sizes are bounded by $O(\sqrt s(1+d\log s))$. By Section~\ref{sec:listiso}, each short-list comparison
introduces at most $O(d\log s)$ copies, while the
paired transporter introduces only a constant
additional factor. The auxiliary permutation
representations used in the consistency reductions
are processed locally and do not enter the recursive
domains. Applying the orbit reduction before each
recursive invocation therefore gives degree at most
$\sqrt s\cdot\poly(d,\log s)\leq s^{3/4}$ whenever
$s>(d+2)^C$, for a sufficiently large absolute
constant $C$. All recursive groups belong to
$\Gamma_d$.

\textbf{Number of recursive computations.}
All tables passed to $\NewRes$ have polynomial size
in the original degree $s$. Indeed, their index sets
have size at most $\max\{s,\log|K_0|\}$, since the
original tables and Abelian projections are indexed
by retained blocks, while the nonabelian tables are
indexed by minimal normal subgroups of the kernel.
Each entry is represented by a coset in the original
permutation group. Larger auxiliary lists are used
only to compute these entries and are not passed
to subsequent quotient descents.
There are at most $O(\log|G|)$ outer restrictions
and $O(\log|K_0|)$ quotient descents per restriction.
Since each descent makes at most one further
invocation of $\NewRes$ over a smaller quotient,
these computations do not form a branching
recursion tree.

Each descent requires polynomially many local
comparisons: the long-list tables are computed
once and reused, the affine dimension recursion
has polynomial size, and the nonabelian root
extension requires at most $|\mathcal D|$ comparisons
per alignment. Corollary~\ref{cor:primitive_lifting}
contributes only polynomially many recursive
requests when processing the child action.
Enumerating small composition factors incurs
only additional gate complexity.
Consequently, the total number of smaller-instance
requests is $s^{O(1)}$, with an absolute exponent
independent of $d$, and the additional computation
is $\poly(s,P)$, where $P=s^{O(1)}d^{O(\log d)}$.

 \textbf{Coherent implementation.}
Suppose an invocation makes at most $R$ recursive
calls and performs at most $F$ additional operations.
To implement it coherently, we retain a reversible
transcript of the computation and pad the local
computations between successive recursive calls.
Thus, the smaller-instance circuit is invoked only
at the $R$ designated recursive-call slots.
Using the coherent amplification procedure of
Section~\ref{sec:quantum}, we implement each bounded-error
subroutine to precision $O(1/((R+1)(F+1)))$.
By a hybrid argument, the resulting computation
has constant error, using $O(R\log(RF+1))$
forward or inverse executions of the smaller-instance
circuit and $\poly(R,F)$ additional gates.
Since $R=s^{O(1)}$ and $F=\poly(s,P)$, the
amplification overhead is polynomial in $s$.

\begin{proof}[Proof of Theorem~\ref{thm:improved_iso}]
The preceding bounds establish Lemma~\ref{lem:newres-degree}.
Correctness follows by simultaneous induction for
string and paired transporters, since every restriction
retains all solutions and every recursive invocation
decreases the permutation degree. The local amplification
procedure maintains a constant success probability
at every recursive level. Let $T(s,d)$ denote the worst-case gate complexity
of either problem on permutation domains of size
at most $s$, after normalizing the input descriptions.
Since $P=s^{O(1)}d^{O(\log d)}$ and $s>(d+2)^C$,
the overhead of implementing the recursive calls
coherently is polynomial in $s$. Thus, we obtain
the recurrence
\[
    T(s,d)\leq
    s^{O(1)}T(\lceil s^{3/4}\rceil,d)
    +s^{O(1)}d^{O(\log d)}.
\]
To bound this recurrence, let $s_0=s$ and
$s_{j+1}=\lceil s_j^{3/4}\rceil$, stopping when
$s_J\leq(d+2)^C$. Since
$\log s_{j+1}\leq(4/5)\log s_j$ above the base-case
threshold, the multiplicative overhead across
all recursive levels is bounded by
\[
    \prod_{j<J}s_j^{O(1)}
    =2^{O(\sum_{j<J}\log s_j)}
    =s^{O(1)}.
\]
At the base case, the classical algorithm
of~\cite[Proposition~7.2]{hjr} takes time
$d^{O(\log d)}$. Consequently, including the
additional computation at each recursive level
and the initial input processing, the overall
running time is $L^{O(1)}d^{O(\log d)}$.
 Finally, by Theorem~\ref{thm:luks-reduction},
bounded-degree graph isomorphism reduces to
polynomially many string stabilizer computations
with $L=n^{O(1)}$. Setting $y=x$ and amplifying
these outermost computations to inverse-polynomial
error gives the desired quantum algorithm for
graph isomorphism running in time
$n^{O(1)}d^{O(\log d)}$.
\end{proof}
\bibliographystyle{alpha}
\bibliography{references}

\end{document}